\documentclass[referee]{raa}

\usepackage{graphicx,times}
\usepackage{natbib}
\usepackage{amssymb,amsmath}
\bibpunct{(}{)}{;}{a}{}{,}
\usepackage{xcolor}

\usepackage[pagebackref=true]{hyperref}
\usepackage{makecell}
\usepackage{float}

\begin{document}

   \title{Accurate extended modified-gradient methods for meshless magnetohydrodynamics}

 \volnopage{ {\bf 20XX} Vol.\ {\bf X} No. {\bf XX}, 000--000}
   \setcounter{page}{1}

   \author{Xiongbiao Tu \inst{1,*}, 
   Yusong Xiao\inst{1}, Fei Liu\inst{1}, Qiao Wang\inst{2,3}, Liang Gao\inst{3,4,5} }

   \institute{ School of Mathematics and Statistics, Hubei Normal University, Huangshi 435002, China;
    {\it tuxb@nao.cas.cn}
    \\
        \and
   National Astronomical Observatories, Chinese Academy of Sciences, Beijing 100101, China;\\
        \and
   School of Astronomy and Space Science, University of Chinese Academy of Sciences, Beijing 100048, China;\\
        \and
   Institute for Frontiers in Astronomy and Astrophysics, Beijing Normal University, Beijing 100875, China;\\
        \and
   School of Physics and Laboratory of Zhongyuan Light, Zhengzhou University, Zhengzhou 450001, China\\
\vs \no
   {\small Received 20XX Month Day; accepted 20XX Month Day}
}

\abstract{
We study the issue of preserving the divergence-free condition of the magnetic field in meshless magnetohydrodynamics (MHD). We present an extended modified-gradient (EMG) meshless scheme that effectively controls magnetic divergence errors. Specifically, we implement the reconstructed magnetic field correction using a Jacobi iteration scheme. We confirm through several numerical experiments, including linear wave, shock tubes, vortices, magnetic field advection, and self-gravitating core collapse, that the EMG method can effectively and quantitatively control divergence errors. Compared with the Powell, Dedner, and CG methods, the numerical results show that our method exhibits lower numerical dissipation than CG and Dedner and can stably resolve long-term fluid structures. 
}

   \authorrunning{Tu et al. }            
   \titlerunning{EMG methods for meshless MHD}  
   \maketitle

%
\section{Introduction}           
\label{sec:intro}
The ideal magnetohydrodynamic (MHD) equations, which describe high-temperature magnetized plasmas and astrophysical flows \citep[e.g. ][]{Marinacci2018,Chaudhuri2026}, take the form of hyperbolic conservation laws and obey the fundamental divergence-free condition $\nabla \cdot \mathbf{B} = 0$. Violating this condition in numerical simulations leads to unphysical Lorentz force directions, severe numerical dissipation, spurious oscillations and even simulation breakdown, making the accurate maintenance of zero magnetic divergence a core challenge for MHD solvers. In addition, \citet{Godunov1972} found that the conservative system can be symmetrized to achieve Galilean invariance with the divergence-free constraint $\nabla \cdot \mathbf{B} = 0$ incorporated. For the purpose of numerical research, one naturally looks for discrete systems that retain the characteristic attributes and internal symmetry of the original system as much as possible. 

Within the structured mesh framework, the divergence-free condition of magnetic fields can be preserved via various constrained transport (CT) techniques \citep[e.g. ][]{Hawley1995,Kawai2013,LOPES2018}. \citet{Toth2000} compared seven schemes that maintain $\nabla \cdot \mathbf{B}=0$, covering the eight-wave formulation, projection scheme, and five different CT schemes. \citet{Rossmanith2006} and \citet{Helzel2011} proposed wave-propagation CT methods that exactly preserve the divergence-free constraint in the differential sense via potential evolution. The well-known MHD codes {\footnotesize ATHENA} and {\footnotesize ATHENA++} employ adaptive mesh refinement and feature a robust CT implementation on regular meshes \citep{Stone2008,Stone2020}. Furthermore, finite element methods with favorable analytical properties offer novel approaches for solving MHD problems \citep[e.g. ][]{Li2021,Ding2024,Mao2025}. 

On the other hand, Lagrangian meshless methods have been developed and extensively utilized owing to their low advection errors and native adaptive resolution capabilities. \citet{Lucy1977} and \citet{Gingold1977} proposed the pioneering meshless technique known as Smoothed Particle Hydrodynamics (SPH), which was later extended by \citet{Borve2001} and \citet{Springel2005}. However, CT techniques are challenging to extend to meshless and moving mesh methods~\citep[e.g. ][]{Mocz2014,Mocz2016}. As a workaround, divergence-cleaning schemes such as the Powell 8-wave scheme \citep{Powell1999} and Dedner cleaning scheme \citep{DEDNER2002} are widely adopted in meshless and moving mesh MHD simulations. \citet{Stasyszyn2013} and \citet{Tricco2012,Tricco2013} investigated divergence-cleaning strategies tailored for MHD-SPH frameworks. Numerous moving mesh methods coupled with divergence cleaning schemes for MHD have seen broad applications \citep[see e.g. ][]{Springel2010,Duffell2011,Pakmor2011,Gaburov2012,Pakmor2013}. While these methods suppress divergence errors within a limited range, they introduce modifications to the MHD equations and could render the discretization non-conservative.

Failure to effectively suppress divergence errors during MHD simulations causes the computed Lorentz force to deviate from orthogonality with the magnetic field \citep{Brackbill1980,Helzel2011}, which further induces artificial numerical dissipation and spurious non-physical results. From a theoretical perspective, all magnetic fields derived from electro-magnetic potentials naturally satisfy $\nabla \cdot \mathbf{B} = 0$. Multiple potential approaches for magnetic field evolution have been studied, among which are Euler potentials \citep{Brandenburg2010}, vector potentials \citep[e.g. ][]{Price2010,Stasyszyn2015,Tu2022}, and dedicated potential solvers for the Maxwell system \citep[e.g. ][]{Xiao2013,Qin2016}. 

Meanwhile, Lagrangian meshless codes such as {\footnotesize GIZMO} \citep{Hopkins2015,Hopkins2016a} perform well in adaptive resolution and complex astrophysical geometries, yet lack a fully conservative, machine-precision divergence-free MHD discretization. Subsequent meshless constrained-gradient (CG) methods \citep{Hopkins2016b} reduce magnetic divergence errors by several orders of magnitude, but residual divergence errors persist and compromise the accuracy of long-term simulations. The meshless Modified-Gradient (MG) method \citep{Tu2026} maintains the divergence-free constraint to machine round-off precision, yet it suffers from suboptimal computational efficiency. In this paper, we present an extended modified gradient (EMG) method that balances accuracy and efficiency to some extent. We have added this method to the {\footnotesize GIZMO} code. The corresponding module is available at \href{https://github.com/tuxb/EMG_patch}{https://github.com/tuxb/EMG$\_$patch}. 

The remainder of this paper is organized as follows. In Section \ref{sect:2}, we present the conservative meshless discrete MHD system. We elaborate on the extended modified gradient scheme to quantify the divergence errors in Section \ref{sect:3}. Several numerical experiments and comparative analyses are presented in Section \ref{sect:4}. Conclusions are summarized in Section \ref{sect:5}.

\section{Numerical method}
\label{sect:2}
\subsection{The magnetohydrodynamic equations}
\label{sect:2.1}
The ideal MHD equations, which neglect viscosity and resistivity, govern magnetized plasmas and take the form of hyperbolic conservation laws. This system consists of continuity, momentum, energy, and magnetic induction equations, and holds for various physical scenarios. The standard conservative form of these equations is written as
\begin{equation}
  \label{eq:cons}
L_{v}(\textbf{U}) + \nabla\cdot\mathbf{F} = 0,
\end{equation}
\begin{equation}
  \label{eq:Bres}
\nabla \cdot \mathbf{B} = 0,
\end{equation}
where $L_{v}(\textbf{U}) = \frac{\partial\textbf{U}}{\partial t} + \nabla\cdot(\mathbf{v}_{\rm f}\otimes\mathbf{U})$, $\mathbf{U}$ is the vector of the conserved variables and $\mathbf{F} = F - \mathbf{v}_{\rm f}\otimes\mathbf{U}$ is the flux, as follows:
\begin{equation} \label{eq:2.1.3}
\textbf{U}=
\left[\begin{array}{c}
   \rho  \\
   \rho \mathbf{v} \\
   \rho e \\
   \mathbf{B}
  \end{array}\right],~ \text{and}~
F =
\left[\begin{array}{c}
   \rho \mathbf{v} \\
   \rho \mathbf{v}\otimes \mathbf{v} + P_{T}\mathcal{I} - \mathbf{B}\otimes\mathbf{B} \\
   (\rho e + P_{T})\mathbf{v} - (\mathbf{v}\cdot \mathbf{B})\mathbf{B} \\
   \mathbf{v}\otimes \mathbf{B} - \mathbf{B}\otimes \mathbf{v}\
   \end{array}\right],
\end{equation}
where $\rho$ is the mass density, $e = u + |\mathbf{B}|^2 /(2\rho) + |\mathbf{v}|^2 /2$ is the total specific energy, $u$ is the internal energy, $P_T = P_{\rm gas} + |\mathbf{B}|^2 /2$ is the total pressure including thermal and magnetic pressures.
The system obeys the equation of state $P_{\rm gas}=(\gamma - 1)\rho u$, where $\gamma$ is a constant  polytropic coefficient. The notation $\otimes$ is a outer product. 
The exact solution of the ideal MHD equations (\ref{eq:cons}) obeys the divergence-free condition (\ref{eq:Bres}). This property prohibits magnetic monopoles, while also preserving the mathematical symmetries and Galilean invariance of the system.

\subsection{Conservative meshless method}
\label{sect:2.2}
Following the frameworks proposed by \citet{Lanson2008a} and \citet{Gaburov2011}, we discretize the conservative MHD system \eqref{eq:cons} via a weighted meshless scheme with a continuous symmetric kernel function $W(\mathbf{x}-\mathbf{x}_{i}, h(\mathbf{x}))$, which is  normalized $\int_{\mathbb{R}^d}W(\mathbf{x}-\mathbf{x}^{\prime}, h(\mathbf{x}^{\prime})) d\mathbf{x}= 1$ at compact support. The fraction function $\psi_{i}(\mathbf{x})$ associated with particle $i$ is defined as
\begin{equation} \label{eq:2.2.1}
\psi_i(\mathbf{x}) = \frac{1}{\omega(\mathbf{x})}W(\mathbf{x} - \mathbf{x}_i,h(\mathbf{x})),
\end{equation}
where $\mathbf{x}_i$ is the position of particle $i$, $\omega(\mathbf{x}) = \sum_{j\in P} W(\mathbf{x}-\mathbf{x}_j,h(\mathbf{x})) $ is the normalization with the kernel size $h(\mathbf{x})$ of function $W$, $\sum_{i\in P}\psi_i(\mathbf{x}) \equiv 1$. $P$ represents the collection of particles distributed across the considered domain. The meshless approximation for the partial derivative of a scalar function $f$ with respect to $\mathbf{x}^{\alpha}$, $\alpha \in \{1,2,3\}$ is expressed as
\begin{equation} \label{eq:2.2.2}
\begin{split} 
D^{\alpha} f_i &= \sum_{j}(f_j-f_i )\textbf{T}^{\alpha\beta}_i(\mathbf{x}_{j}-\mathbf{x}_i)^{\beta} \psi_{j}(\mathbf{x}_i)\\
&= \sum_{j}(f_j-f_i)\tilde{\psi}_{j}^{\alpha}(\mathbf{x}_i),
\end{split}
\end{equation}
where $j$ refers to all neighbours of particle $i$, and $\tilde{\psi}_{j}^{\alpha}(\mathbf{x}_i) = \textbf{T}^{\alpha\beta}_i(\mathbf{x}_{j}-\mathbf{x}_i)^{\beta} \psi_{j}(\mathbf{x}_i)$. We use the Einstein summation convention for repeated indices $\beta$, and similarly for the rest of this paper. The components of a $3\times3$ matrix $\textbf{E}^{\alpha\beta}_i = \sum_{j\in P}(\mathbf{x}_{j}-\mathbf{x}_i)^{\alpha}(\mathbf{x}_{j}-\mathbf{x}_i)^{\beta}\psi_j(\mathbf{x}_i),$ $\alpha,\beta=1,2,3$ and $\textbf{T}_i = \textbf{E}_i^{-1}$. This approximation estimator has been extensively adopted in various existing studies \citep[e.g. ][]{Onate1996, Lanson2008a, Lanson2008b, Luo2008, Gaburov2011, Hopkins2015}. 

We discretize the conservative system (\ref{eq:cons}) using the conservative meshless method reported in our recent paper \citep{Tu2026}, yielding the discrete equation below
\begin{equation}
  \label{eq:2.2.3}
\frac{d }{dt}(V_{i}\mathbf{U}_{i}) + \sum_{j}\tilde{\mathbf{F}}_{ij}\cdot\mathbf{\hat{A}}_{ij}  = 0,
\end{equation}
\noindent where $j$ refers to neighboring particles interacting with particle $i$, $V_i$ is the ``effective volume'' of particle $i$, $\mathbf{\hat{A}}_{ij}^{\alpha} = V_{i}\tilde{\psi}_{j}^{\alpha} (\mathbf{x}_{i})-V_{j} \tilde{\psi}_{i}^{\alpha}(\mathbf{x}_{j})$ for $\alpha=1,2,3$ is the normal vector of the virtual interface, and the magnitude of this virtual interface area is $|\mathbf{\hat{A}}_{ij}|$. 

For each particle $i$, we define a collection of conservative quantities: the mass $m_i$, momentum $\mathbf{P}_i$, total energy $E_i$, and weighted magnetic field $\mathcal{B}_i$, which are expressed as
\begin{equation}
  \label{eq:2.2.4}
Q_i = 
\left(\begin{array}{c}
   m_i  \\
   \mathbf{P}_i \\
   E_i \\
   \mathcal{B}_i
  \end{array}\right)
= 
V_i\mathbf{U}_{i}.
\end{equation}
We perform temporal discretization on Equation~(\ref{eq:2.2.3}) and obtain the following discrete equation
\begin{equation}
  \label{eq:2.2.5}
Q^{(n+1)}_i = Q^{(n)}_i + \Delta t \sum_{j}\hat{\mathbf{F}}_{ij}^{(n+1)},
\end{equation}
where $\hat{\mathbf{F}}_{ij}=-\tilde{\mathbf{F}}_{ij}\cdot\mathbf{\hat{A}}_{ij}$ and $\hat{\mathbf{F}}_{ij}^{(n+1)}$ is a proper backward approximation of the numerical flux at the end of each timestep. If $\hat{\mathbf{F}}_{ij}^{(n+1)}$ satisfies the antisymmetry property, i.e., $\hat{\mathbf{F}}_{ij}^{(n+1)} = -\hat{\mathbf{F}}_{ji}^{(n+1)}$, the numerical scheme~(\ref{eq:2.2.5})  retains the conservation property.

\section{Numerical implementation}
\label{sect:3}

The rules for timestep size, slope limiter criteria, and the computation of numerical fluxes follow those presented in our recent paper \citep{Tu2026}. The adaptive time-stepping strategy can be employed in this work. There are only discrepancies in the reconstructed magnetic field values $\mathbf{B}_i^{\prime}$; we discuss these differences in what follows. Unlike the implicit MG scheme, our new scheme uses an iterative procedure to control divergence errors. In accordance with Gauss's law, the divergence of the magnetic field is approximated as follows:
\begin{equation} \label{eq:3.1}
\nabla\cdot \mathbf{B}_i = \frac{1}{V_i}\sum_j\Phi_{ij},
\end{equation}
where $j$ refers to neighboring particles interacting with particle $i$, and $\Phi_{ij}$ represents the magnetic flux that passes through the virtual interface between particles $i$ and $j$. Specifically, $\Phi_{ij}$ is approximated via:
\begin{equation} \label{eq:3.2}
\Phi_{ij}= \frac{1}{2}(\mathbf{B}_i^{\prime} + \mathbf{B}_j^{\prime})\mathbf{\hat{A}}_{ij},
\end{equation}
where $\mathbf{B}_i^{\prime}$ and $\mathbf{B}_j^{\prime}$ represent the reconstructed values of the magnetic field on both sides of the virtual interface, which are computed via:
\begin{equation} \label{eq:reconB}
{\mathbf B}_{k}^{\prime} = {\mathbf B}_k + (\nabla\otimes {\mathbf B})_{k} \cdot(\mathbf{x}_{ij}-\mathbf{x}_k) ~~\text{for}~~ k = (i,j),
\end{equation}
where $\mathbf{x}_{ij}=\frac{1}{2}(\mathbf{x}_i+\mathbf{x}_j)$, and $\nabla\otimes {\mathbf B}$ denotes the discrete gradient tensor of the magnetic field ${\mathbf B}$. Thus, Equation~(\ref{eq:3.1}) takes the following form:
\begin{equation} \label{eq:3.4}
\nabla\cdot \mathbf{B}_i = \frac{1}{V_i}\sum_j\frac{1}{2}(\mathbf{B}_i^{\prime} + \mathbf{B}_j^{\prime})\mathbf{\hat{A}}_{ij}.
\end{equation}
We then reformulate Equation~(\ref{eq:3.4}) to express the magnetic flux of the $i$-th virtual cell
\begin{equation} \label{eq:3.5}
\begin{split}
(V\nabla\cdot \mathbf{B})_i =& \frac{1}{2} \sum_j \biggl[{\mathbf B}_i + (\nabla\otimes {\mathbf B})_i \cdot(\mathbf{x}_{ij}-\mathbf{x}_i) + {\mathbf B}_{j} + \\
	&(\nabla\otimes {\mathbf B})_j \cdot(\mathbf{x}_{ij}-\mathbf{x}_j)\biggr]\mathbf{\hat{A}}_{ij}.\\
\end{split}
\end{equation}
 
Conventionally, the Powell scheme \citep{Powell1999} is adopted as a cleaning scheme to preserve symmetry and guarantee numerical stability. The Dedner cleaning scheme \citep{DEDNER2002} is also indispensable; otherwise, numerical convergence may fail to be achieved. 

In contrast to divergence cleaning schemes, we attempt to effectively control magnetic fluxes in Equation~(\ref{eq:3.5}) by introducing tensor gradient corrections to the magnetic field. Following the MG method \citep{Tu2026}, we substitute $(\nabla\otimes {\mathbf B})_i$ and $(\nabla\otimes {\mathbf B})_j$ in Equation~(\ref{eq:3.5}) with $(\nabla\otimes {\mathbf B})_i + c_i Q_{ij}$ and $(\nabla\otimes {\mathbf B})_j + c_j Q_{ji}$, respectively. Clearly, there are multiple possible choices for $Q_{ij}$. As one alternative, we set $Q_{ij} = -\gamma_{ij}\mathbf{\hat{A}}_{ij}(\mathbf{x}_{ij}-\mathbf{x}_i)^{\top}$, where $\gamma_{ij}$ is an optional scalar. Here, we choose $\gamma_{ij} = \dfrac{1}{|\mathbf{\hat{A}}_{ij}|\cdot|\mathbf{x}_{ij}-\mathbf{x}_i|^2}$. Owing to the antisymmetry relation $\mathbf{\hat{A}}_{ij} = -\mathbf{\hat{A}}_{ji}$, we can readily verify that $Q_{ij}=Q_{ji}$. In this sense, the increment of the reconstructed magnetic field $\mathbf{B}_i^{\prime}$ reads $-c_i\mathbf{\hat{n}}_{ij}$, with $\mathbf{\hat{n}}_{ij}$ being the unit vector parallel to $\mathbf{\hat{A}}_{ij}$. Subsequently, we set the right-hand side of Equation~(\ref{eq:3.5}) to zero, which yields the equations shown below:

\begin{equation} \label{eq:linear}
\begin{split}
\sum_j \big(c_i |\mathbf{\hat{A}}_{ij}| - c_j |\mathbf{\hat{A}}_{ji}|\big) &= S_i, ~~ \{ i\in P \},
\end{split}
\end{equation}
where $S_i = \sum_j\bigg[{\mathbf B}_i + (\nabla\otimes {\mathbf B})_i \cdot(\mathbf{x}_{ij}-\mathbf{x}_i) + {\mathbf B}_{j} + (\nabla\otimes {\mathbf B})_j \cdot(\mathbf{x}_{ij}-\mathbf{x}_j)\bigg]\mathbf{\hat{A}}_{ij}$.

For Equations~(\ref{eq:linear}), we adopt a Jacobi iterative scheme to solve them, as described below:
\begin{equation} \label{eq:3.7}
\begin{split}
c_i^{k+1} = b_i + \sum_j a_{ij} c_j^{k}, ~~ k= 0, 1, \cdots, l. ~~ \{ i\in P \}
\end{split}
\end{equation} 
where $b_i = \dfrac{S_i}{\sum_j|\mathbf{\hat{A}}_{ij}|}$ and $a_{ij}=\dfrac{|\mathbf{\hat{A}}_{ji}|}{\sum_j |\mathbf{\hat{A}}_{ij}|}$.
The coefficient matrix $\{a_{ij}\}$ and the vector $b$ remain constant at each iteration, which enables effective multithreaded parallelization. We implement our scheme using a shared-memory multithreaded code. In subsection~\ref{sec:num5}, we show that an average of $20$ iterations per time step does not introduce substantial computational overhead. We employ two types of iteration stopping criteria: $\max_{i\in P}\{\big|S_i - \sum_j \big(c_i^{l} |\mathbf{\hat{A}}_{ij}| -c_j^{l} |\mathbf{\hat{A}}_{ji}|\big)\big|\}< 2\varepsilon_s$ or a fixed iteration number $N_{\rm max}$, i.e., $l = N_{\rm max}-1$ in Equation~(\ref{eq:3.7}). 

In the ideal purely advective case, the relative positions of particles remain unchanged, and the magnetic field value at each particle also remains unchanged. Consequently, Equations~(\ref{eq:linear}) are time-independent, so their solution does not evolve with time. In practical numerical evolution for advection problems, the coefficient matrix and right-hand side of Equations~(\ref{eq:linear}) are only slightly perturbed relative to those from previous steps. As a result, the solution of Equations~(\ref{eq:linear}) differs only slightly from earlier solutions and can be well approximated by them. We will demonstrate this statement via the field-loop advection test in subsection~\ref{sec:num4}.

It is worth noting that the following equality holds exactly in the iteration sequence: 
\begin{equation} \label{eq:3.8}
\begin{split}
b_i + \sum_j a_{ij} c_j^{l} - c_i^{l+1} \equiv 0, ~~ \{ i\in P \}.
\end{split}
\end{equation}
This means that the following equality holds exactly in the iteration sequence
\begin{equation} \label{eq:3.9}
\begin{split}
S_i - \sum_j \big(c_i^{l+1} |\mathbf{\hat{A}}_{ij}| - c_j^{l} |\mathbf{\hat{A}}_{ji}|\big) \equiv 0, ~~ \{ i\in P \}.
\end{split}
\end{equation}
We therefore draw the following conclusions:
\begin{equation} \label{eq:3.10}
(V\nabla\cdot \mathbf{B})_{i,\rm E} = \sum_j\frac{1}{2}(\mathbf{B}_{i,\rm E}^{\prime} + \mathbf{B}_{j,\rm E}^{\prime})\mathbf{\hat{A}}_{ij} \equiv 0,
\end{equation}
\noindent where the corrected magnetic field reconstruction values are as follows:
\begin{equation} \label{eq:3.11}
\begin{split}
{\mathbf B}_{i,\rm E}^{\prime} &= {\mathbf B}_i + (\nabla\otimes {\mathbf B})_{i} \cdot(\mathbf{x}_{ij}-\mathbf{x}_i) - c_i^{l+1}\mathbf{\hat{n}}_{ij},\\
{\mathbf B}_{j,\rm E}^{\prime} &= {\mathbf B}_j + (\nabla\otimes {\mathbf B})_{j} \cdot(\mathbf{x}_{ij}-\mathbf{x}_j) - c_j^{l}\mathbf{\hat{n}}_{ji}.
\end{split}
\end{equation}
When we adopt the iteration stopping criterion $\max_{i\in P}\{\big|S_i - \sum_j \big(c_i^{l} |\mathbf{\hat{A}}_{ij}| -c_j^{l} |\mathbf{\hat{A}}_{ji}|\big)\big|\}< 2\varepsilon_s$, we obtain the truncated divergence error:
\begin{equation} \label{eq:3.12}
(V\nabla\cdot \mathbf{B})_{i,\rm T} = \sum_j\frac{1}{2}(\mathbf{B}_{i,\rm T}^{\prime} + \mathbf{B}_{j,\rm T}^{\prime})\mathbf{\hat{A}}_{ij} < \varepsilon_s,
\end{equation}
\noindent where the corrected magnetic field reconstruction values are as follows:
\begin{equation} \label{eq:3.13}
\begin{split}
{\mathbf B}_{i,\rm T}^{\prime} &= {\mathbf B}_i + (\nabla\otimes {\mathbf B})_{i} \cdot(\mathbf{x}_{ij}-\mathbf{x}_i) - c_i^{l}\mathbf{\hat{n}}_{ij},\\
{\mathbf B}_{j,\rm T}^{\prime} &= {\mathbf B}_j + (\nabla\otimes {\mathbf B})_{j} \cdot(\mathbf{x}_{ij}-\mathbf{x}_j) - c_j^{l}\mathbf{\hat{n}}_{ji}.
\end{split}
\end{equation}
For each particle pair $(i,j)$, we substitute the corrected reconstructed magnetic fields $(\mathbf{B}_{i,\rm T}^{\prime},\mathbf{B}_{j,\rm T}^{\prime})$ and $(\mathbf{B}_{i,\rm E}^{\prime},\mathbf{B}_{j,\rm E}^{\prime})$ for the reconstructed magnetic field values in Equation~(22) of our recent paper \citep{Tu2026}. 
Likewise, we enforce the mean value $\bar{B}_{x,ij,K}^{\prime\prime\prime}$ across the virtual face
\begin{equation} \label{eq:3.14}
\bar{B}_{x,ij,K}^{\prime\prime\prime} = \frac{1}{2}\big(B_{x,i, K}^{\prime\prime\prime} + B_{x,j, K}^{\prime\prime\prime}\big), ~~\text{for}~~K = {(\rm T,E)},
\end{equation}
where $B_{x,i, K}^{\prime\prime\prime}$ and $B_{x,j, K}^{\prime\prime\prime}$ are the components of $\mathbf{B}_{i,K}^{\prime}$ and $\mathbf{B}_{j,K}^{\prime}$ along the normal direction $\hat{\mathbf{A}}_{ij}$. We then perform two flux calculations as reported in the paper to obtain $\hat{\mathbf{F}}_{ij,{\rm T}}^{(n+1)}$ and $\hat{\mathbf{F}}_{ij,{\rm E}}^{(n+1)}$. In our discrete Equations~(\ref{eq:2.2.5}), $\hat{\mathbf{F}}_{ij,{\rm T}}^{(n+1)}$ is employed for the evolution of mass $m_i$, momentum $\mathbf{P}_i$, and energy $E_i$, while $\hat{\mathbf{F}}_{ij,{\rm E}}^{(n+1)}$ is employed for the evolution of the weighted magnetic field $\mathcal{B}_i$.

Thus, our scheme can quantitatively control the divergence errors according to Equations~(\ref{eq:3.10}) and~(\ref{eq:3.12}) throughout the entire evolution sequence, while preserving the conservation of mass, momentum, and energy.

In this section, we introduce an extended modified gradient (EMG) scheme for meshless MHD. Moreover, several important points should be noted: 

(1) The initial iteration guess for particle $i$ at the $n$-th time step is obtained by interpolation using coefficients from the preceding two time steps, i.e.,
\begin{equation} \label{eq:3.15}
c_i^0\big|_{t=n\Delta t} = 2c_i^{l+1}\big|_{t=(n-1)\Delta t} - c_i^{l+1}\big|_{t=(n-2)\Delta t}.
\end{equation}

(2) Our EMG scheme removes the requirement for source terms.

\section{Numerical Tests}
\label{sect:4}

In the following, we carry out a set of 2D and 3D numerical experiments to validate the EMG scheme and compare the numerical results with those obtained from the Dedner, CG, and MG methods. We use EMG-N2 to denote the EMG scheme with an iteration stopping criterion: a fixed iteration number $N_{\rm max}=2$, i.e., two iterations, and EMG-$x$ to denote the EMG scheme with an iteration stopping criterion: $\max_{i\in P}\{\big|S_i - \sum_j \big(c_i^{l} |\mathbf{\hat{A}}_{ij}| -c_j^{l} |\mathbf{\hat{A}}_{ji}|\big)\big|\}< 2\varepsilon_s$ with $\varepsilon_s = 10^{-x}$. We use $\log_{10}(h_i|\nabla\cdot \mathbf{B}|_{i,{\rm T}}/|\mathbf{B}_i|)$ to denote the map of the truncation divergence error of the EMG scheme. For the other methods, we adopt the same label under the interpretation of ``zero truncation". In addition, $N_{\rm NGB}$ represents the number of neighboring particles for the meshless scheme.

\subsection{Linear wave convergence}
\label{sec:num1}
We begin with a linear wave convergence test in a 2D periodic domain. The computational domain spans $0 \le x \le 2/\sqrt{5}$ and $0 \le y \le 1/\sqrt{5}$. We employ $2N\times N$ particles $(N = 16, 32, 64, 128, 256, 512)$ and initialize the conserved variable state vector $q = (\rho, \rho \mathbf{v}, \mathbf{B}, \rho e)^{\top}$ in the rotated coordinate frame $(x_1,x_2)$ via
\begin{equation} \label{eq:5.1.1}
\begin{split}
q^{0} &= \bar{q} + \varepsilon R_{\kappa}\cos(2\pi x_1/\lambda)\\
x_1 &= x\cos\theta + y\sin\theta \\
x_2 &=-x\sin\theta + y\cos\theta,
\end{split}
\end{equation}
where $\bar{q}$ is the mean background state, $\varepsilon = 10^{-6}$ is the wave amplitude, $R_{\kappa}$ is the right eigenvector in conserved variables for wave mode $\kappa$, following the initial condition given in \citet{Gardiner2005}. The linear wave propagates at an angle $\theta = \tan^{-1}(2)$ with respect to the $x$-axis and has a wavelength $\lambda = 2/5$. The mean background state is $\{\bar{\rho}, \bar{v}^1, \bar{v}^2, \bar{v}^3, \bar{B}^1, \bar{B}^2, \bar{B}^3, \bar{P}_{\rm gas}\} = \{1, 0, 0, 0, 1, \sqrt{2}, 1/2, 3/5\}$ with $\gamma =5/3$. Under this setup, the system admits the local reference solution
\begin{equation} \label{eq:5.1.2}
q(t) = \bar{q} + \varepsilon R_{\kappa}\cos(2\pi(x_1 - c_{\kappa} t)/\lambda), 
\end{equation}
where $c_{\kappa}$ is the wave speed corresponding to each right eigenvector $R_{\kappa}$; the slow mode speed $c_s = 1/2$, the Alfv\'en speed $c_a = 1$, and the fast mode speed $c_f = 2$.

\begin{figure*}[!tp]
\centering
\includegraphics[width=1.\linewidth]{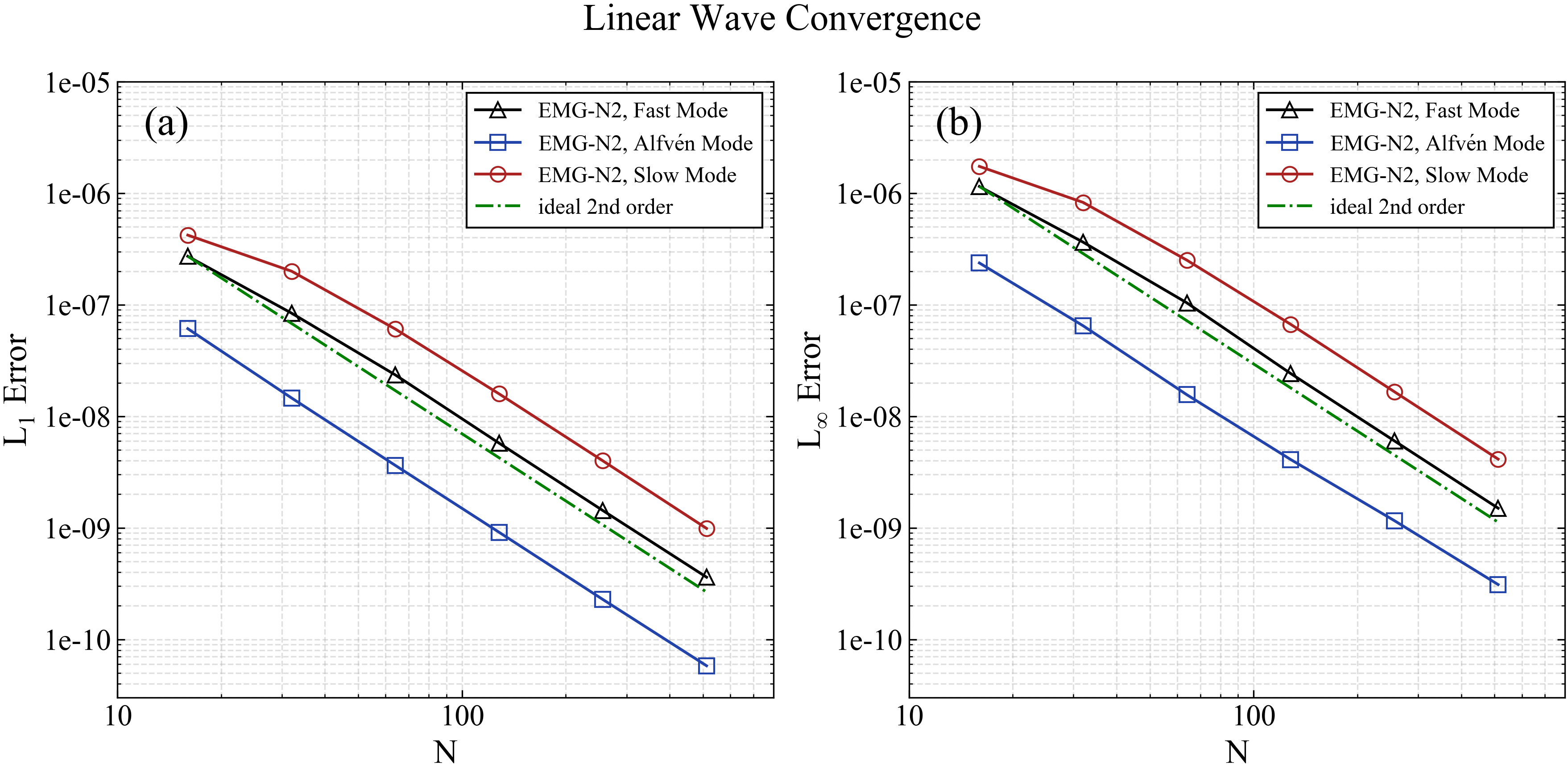}
\caption{{Linear wave convergence test. We present the norms of the ${\rm L_1}$ (left) and ${\rm L_\infty}$ (right) error vectors versus $N$ for fast, Alfv\'en, and slow modes obtained with the EMG-N2 scheme. The lines are power law curve fits to the data.}}
\label{Fig:num1-1}
\end{figure*}

We calculate the errors of the numerical solution $q^{n}$ after propagating the wave for a distance equal to $1$ wavelength. Hence, the system is evolved for a time $t = \lambda/c_{\kappa}$. For each component $k$ of the conserved variable vector $q$ we calculate the ${\rm L_1}$ error and ${\rm L_\infty}$ error with
respect to the reference solution
\begin{equation} \label{eq:5.1.3}
\begin{split}
\delta^{1} q_{k} &= \sum_{i}|q_{i,k}^{n} - q(t)_{i,k}|V_i, \\
\delta^{\infty} q_{k} &= \max_{i}|q_{i,k}^{n} - q(t)_{i,k}|,
\end{split}
\end{equation}
where $V_i$ is the volume of particle $i$. We use the EMG-N2 scheme to execute this test. In Figure~\ref{Fig:num1-1}, we plot the norms of the ${\rm L_1}$ and ${\rm L_\infty}$ error vectors 
\begin{equation} \label{eq:5.1.4}
\|\delta^{1} q\| = \sqrt{\sum_k (\delta^{1} q_{k})^2}, ~~\text{and}~~ \|\delta^{\infty} q\| = \sqrt{\sum_k (\delta^{\infty} q_{k})^2}
\end{equation}
for the fast, Alfv\'en, and slow modes. These plots show that the solutions of our EMG-N2 scheme for each wave mode converge at approximately second order accuracy. Furthermore, the numerical convergence results obtained with the EMG-7 and EMG-10 schemes are exactly identical to those of EMG-N2.

\subsection{Circularly polarized Alfv\'en wave}
\label{sec:num2}
Next, we conduct the circularly polarized Alfv\'en wave test originally proposed by \citet{Toth2000}. \citet{Gardiner2008} generalized this test to the 3D case at an oblique angle relative to the Cartesian coordinate frame, and we follow this setup. In the 3D periodic boundary condition $(0 \le x \le 3.0$, $0 \le y \le 1.5$, and $0 \le z \le 1.5)$, we employ $2N\times N\times N$ particles $(N = 8, 16, 32, 64, 128)$ and initialize primitive variable state vector $(\rho, v^1, v^2, v^3, B^1, B^2, B^3, P_{\rm gas})$ $= \{1, v^1,$ $0.1\sin(2\pi x_1),$ $0.1\cos(2\pi x_1),$ $1, 0.1\sin(2\pi x_1),$ $0.1\cos(2\pi x_1),$ $0.1\}$ with $\gamma =5/3$ in the rotated coordinate frame $(x_1,x_2,x_3)$, as follows 
\begin{equation} \label{eq:5.2.1}
\begin{split}
x_1 &= x\cos\alpha\cos\beta + y\cos\alpha\sin\beta + z\sin\alpha \\
x_2 &=-x\sin\beta + y\cos\beta \\
x_3 &=-x\sin\alpha\cos\beta - y\sin\alpha\sin\beta + z\cos\alpha,
\end{split}
\end{equation}
where $\sin\alpha = 2/3$ and $\sin\beta = 2/\sqrt{5}$. The velocity components $v^1 = (0, 1)$ for traveling or standing Alfv\'en waves respectively.
Under this setup, the system has an analytic, non-linear solution. The Alfv\'en wave propagates in the direction $(1/3,2/3,2/3)$ and has a wavelength $\lambda = 1$. 

\begin{figure*}[!tp]
\centering
\includegraphics[width=1.\linewidth]{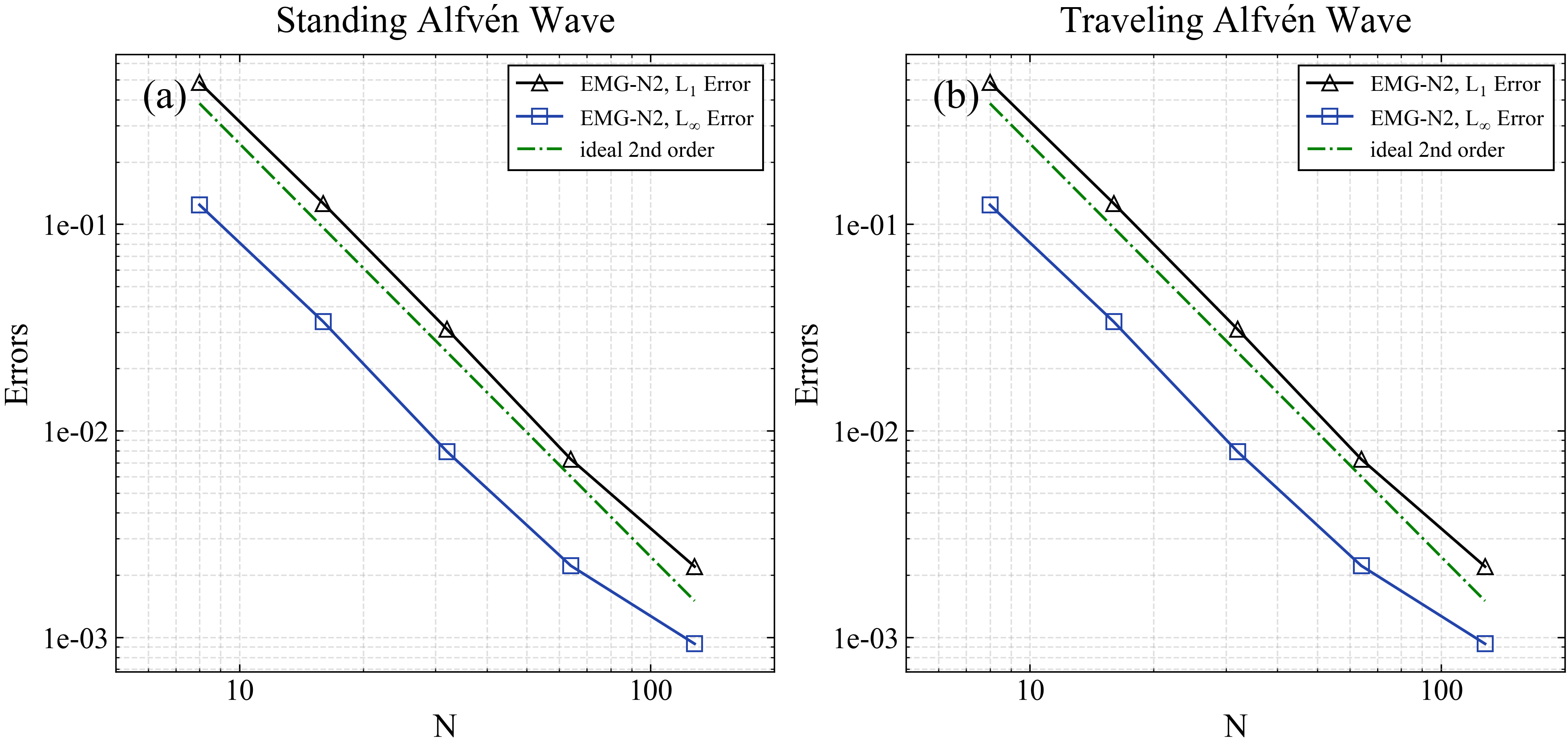}
\caption{{ Circularly polarized Alfv\'en wave test. We present the norms of the ${\rm L_1}$ and ${\rm L_\infty}$ error vectors versus $N$ for standing (left) and traveling (right)  Alfv\'en waves obtained with the EMG-N2 scheme. The lines are power law curve fits to the data.}}
\label{Fig:num2-1}
\end{figure*}

\begin{figure*}[!tp]
\centering
\includegraphics[width=1.\linewidth]{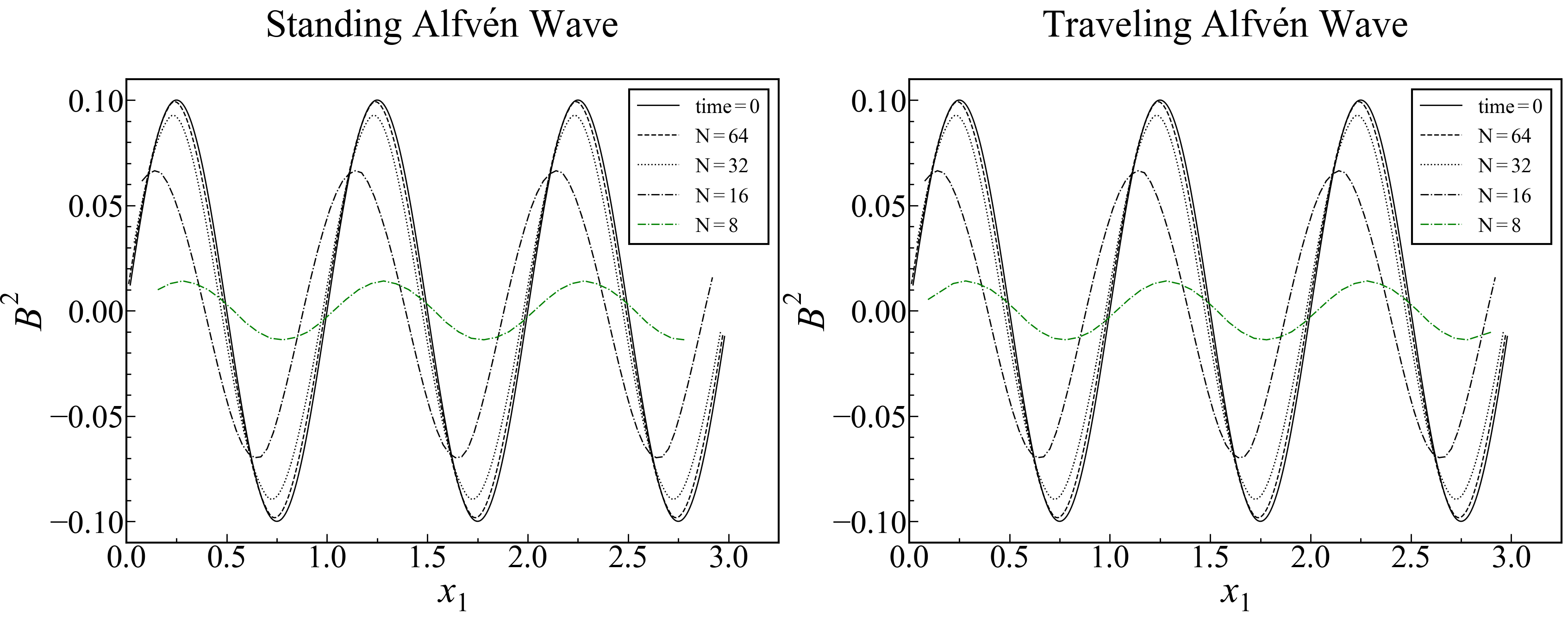}
\caption{{ Circularly polarized Alfv\'en wave test. We plot $B^2$ versus $x_1$ at $t = 5$ for the standing (left) and traveling (right) circularly polarized Alfv\'en waves obtained with the EMG-N2 scheme. For comparison, we include the initial states at $t = 0$ for the $N = 64$ case.}}
\label{Fig:num2-2}
\end{figure*}

\begin{figure*}[!tp]
\centering
\includegraphics[width=0.8\linewidth]{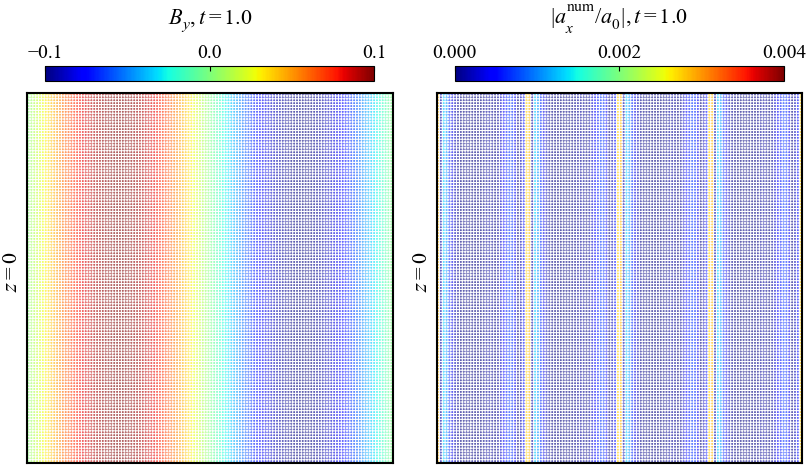}
\caption{{Circularly polarized Alfv\'en wave test. We show the patterns of $B_y$ (left) and $|a^{\rm num}_{i,x}/a_0|$ (right) with $128^3$ particles on the surface $z = 0$ at $t = 1$ for the traveling Alfv\'en wave obtained with the EMG-N2 scheme.}}
\label{Fig:num2-3}
\end{figure*}

We calculate the errors of the numerical solution after propagating the wave for a distance equal to $1$ wavelength. Hence, the system is evolved for a time $t = \lambda/c_{a} = 1$ and is expected to return to its initial state. We perform this test using the EMG-N2 scheme. For the variable vector $(v^2, v^3, B^2, B^3)$, we calculate the ${\rm L_1}$ error and ${\rm L_\infty}$ error. In Figure~\ref{Fig:num2-1}, we plot the norms of the ${\rm L_1}$ and ${\rm L_\infty}$ error vectors (as defined in Equation~\ref{eq:5.1.4}). These plots show that the solutions of the EMG-N2 scheme converge at approximately second order accuracy. In Figure~\ref{Fig:num2-2}, we present the scatter plots of $B^2$ versus $x_1$ for both standing and traveling wave modes after propagating for a time $t = 5$. Owing to the three-dimensional projection onto one dimension, many projected values appear at the same $x_1$-position. The absence of scatter points indicates good symmetry in the numerical results. The EMG-7 and EMG-10 schemes also yield second order convergence results highly consistent with those from the EMG-N2 scheme, and we do not present them further here. We also carry out a test of a traveling Alfv\'en wave propagating along the $x$-axis in a unit periodic cube domain. In this case, the $x$-component of the analytical acceleration is zero. We take the $x$-component of the numerical acceleration as $a^{\mathrm{num}}_{x}$ and use $|a^{\mathrm{num}}_{x}/a_0|$ (where $a_0 = 0.2\pi$ is the amplitude of the exact acceleration) as the indicator of the spurious force. In Figure~\ref{Fig:num2-3}, we present the patterns of $B_y$ and $|a^{\mathrm{num}}_{x}/a_0|$ on the surface $z=0$ at $t=1$. The results show that this indicator for the EMG scheme is less than $0.004$.

\subsection{Brio-Wu shocktube}
\label{sec:num3}
In this subsection we present the results of the Brio-Wu shocktube problem. In the 2D periodic boundary condition $(0 \le x \le 4.0$ and $0 \le y \le 0.25)$, we employ $896\times56$ particles and initialize the left-state vector as $(\rho, v^1, v^2, v^3, B^1, B^2, B^3, P_{\rm gas})$ $= (1, 0, 0, 0, 0.75, 1, 0, 1)$  and the right-state $(0.125, 0, 0, 0, 0.75, -1, 0, 0.1)$ with $\gamma =2$, following the initial conditions given in \citet{Brio1988}. The $x$-extent of the computational domain is set sufficiently large such that shock evolution remains free from boundary influences over the entire simulation time.

\begin{figure*}[htpb]
\centering
\includegraphics[width=1.0\linewidth]{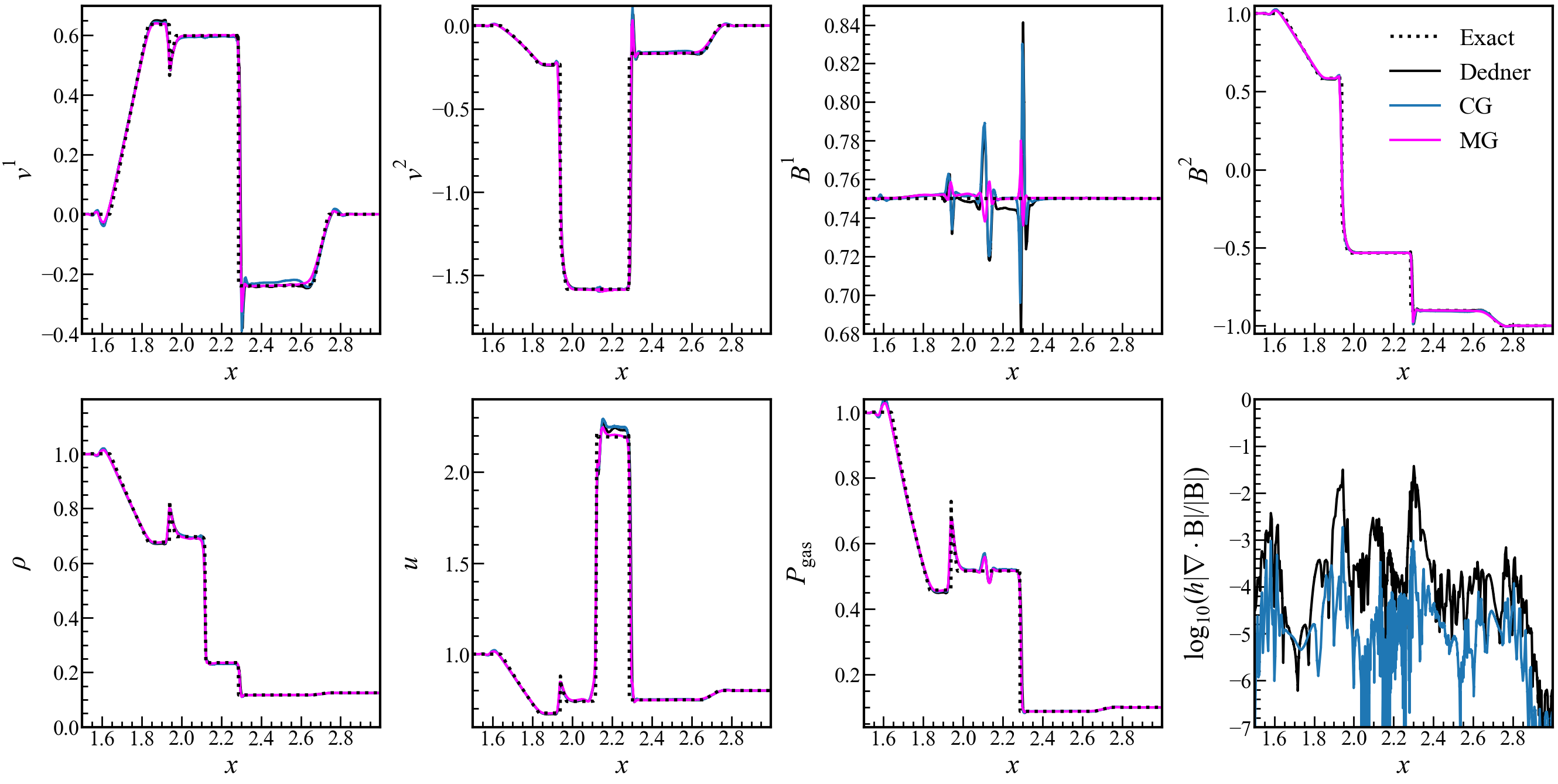}
\caption{{ Brio-Wu shock tube at $t=0.2$. We show profiles of density, velocity, magnetic field, internal energy, gas pressure and the map of the divergence error $\log_{10}(h_i|\nabla\cdot \mathbf{B}|_{i,{\rm T}}/|\mathbf{B}_i|)$ obtained with the Dedner method (dark line), CG method (blue line), MG method (purple line) and the exact solution (dashed line), respectively.}}
\label{Fig:num3-1}
\end{figure*}

\begin{figure*}[htpb]
\centering
\includegraphics[width=1.0\linewidth]{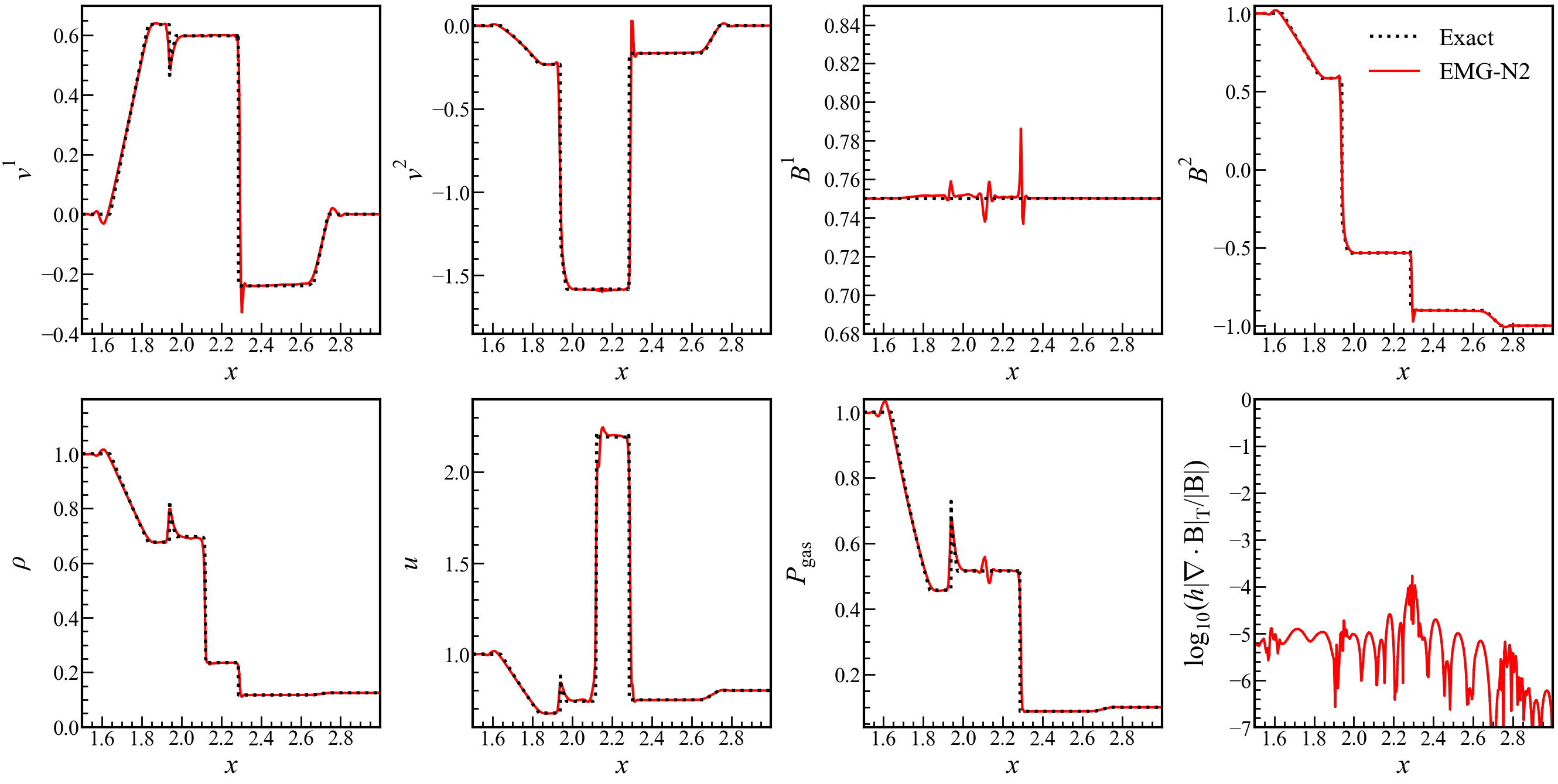}
\caption{{ Brio-Wu shock tube at $t=0.2$. We show profiles of density, velocity, magnetic field, internal energy, gas pressure and the map of the divergence error $\log_{10}(h_i|\nabla\cdot \mathbf{B}|_{i,{\rm T}}/|\mathbf{B}_i|)$ obtained with the EMG-N2 scheme (red line)  and the exact solution (dashed line), respectively.}}
\label{Fig:num3-2}
\end{figure*}
\begin{figure*}[htpb]
\centering
\includegraphics[width=1.0\linewidth]{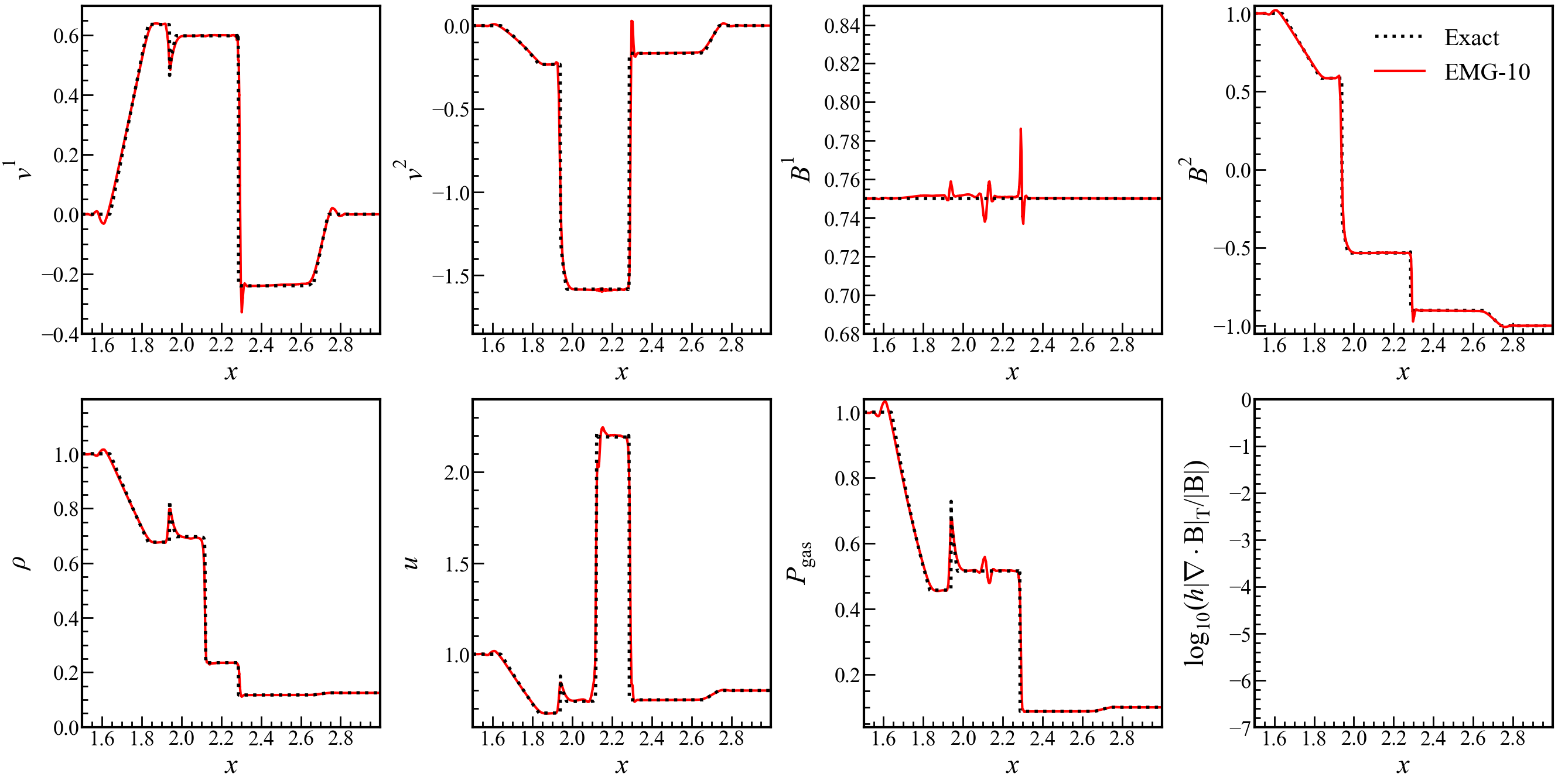}
\caption{{ Brio-Wu shock tube at $t=0.2$. We show profiles of density, velocity, magnetic field, internal energy, gas pressure and the map of the divergence error $\log_{10}(h_i|\nabla\cdot \mathbf{B}|_{i,{\rm T}}/|\mathbf{B}_i|)$ obtained with the EMG-10 scheme (which satisfies $\max_{i}(|V\nabla\cdot \mathbf{B}|_{i,\mathrm{T}})<10^{-10}$) (red line)  and the exact solution (dashed line), respectively.}}
\label{Fig:num3-3}
\end{figure*}
\begin{figure*}[htpb]
\centering
\includegraphics[width=1.0\linewidth]{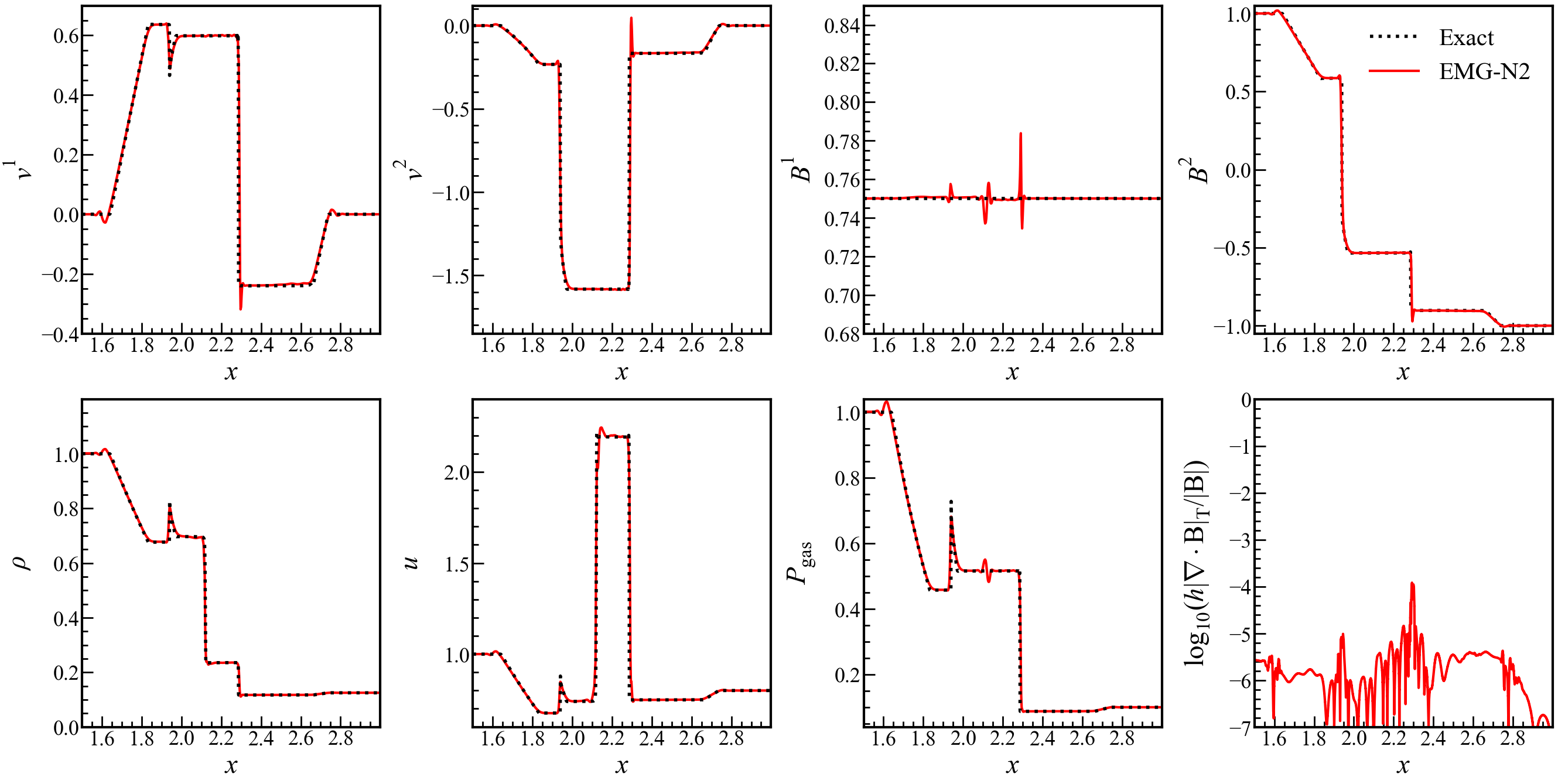}
\caption{{Brio-Wu shock tube with $1792\times 112$ particles at $t=0.2$. We show profiles of density, velocity, magnetic field, internal energy, gas pressure and the map of the divergence error $\log_{10}(h_i|\nabla\cdot \mathbf{B}|_{i,{\rm T}}/|\mathbf{B}_i|)$ obtained with the EMG-N2 scheme (red line) and the exact solution (dashed line), respectively.}}
\label{Fig:num3-4}
\end{figure*}

\begin{figure*}[htpb]
\centering
\includegraphics[width=0.9\linewidth]{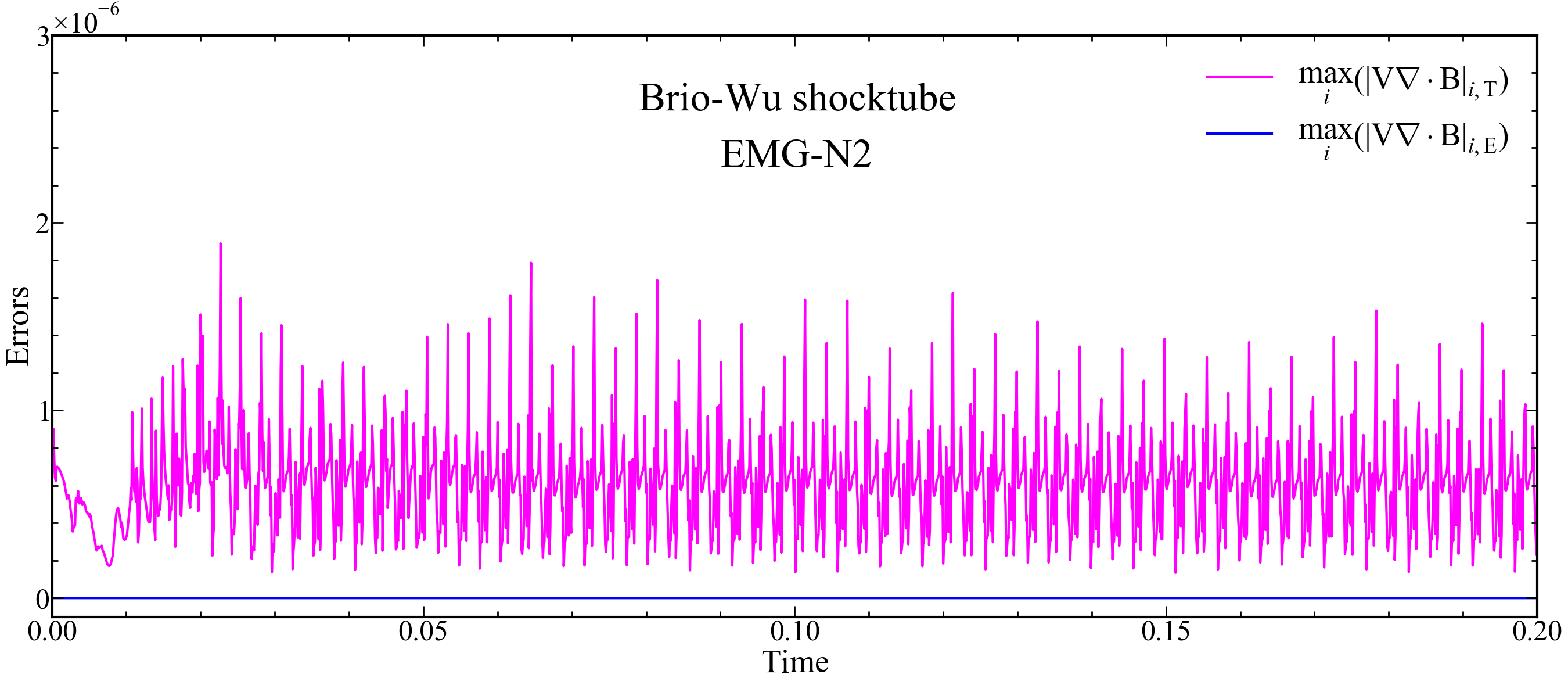}
\caption{{ Brio-Wu shock tube. We present the time evolution of $\max_i(|V\nabla\cdot \mathbf{B}|_{i,{\rm T}})$ and $\max_i(|V\nabla\cdot \mathbf{B}|_{i,{\rm E}})$ for the Brio-Wu shock tube obtained with the EMG-N2 scheme over the time interval $[0, 0.2]$.}}
\label{Fig:num3-5}
\end{figure*}

The Brio-Wu MHD shocktube test is designed to assess the abilities of shock-capturing and magnetic divergence error control. We perform this test using the EMG-N2 and EMG-10 schemes. Numerical results obtained with EMG-N2 and EMG-10 are presented and compared with the Dedner cleaning scheme, CG, and MG methods. Figures~\ref{Fig:num3-1} -- \ref{Fig:num3-3} show the profiles of density, velocity, magnetic field, internal energy, gas pressure, and divergence errors yielded by the Dedner, CG, MG, EMG-N2 and EMG-10 schemes at $t = 0.2$.

As illustrated in Figure~\ref{Fig:num3-1}, the Dedner and CG methods produce pronounced unphysical oscillations in $B^1$, accompanied by widespread non-negligible magnetic divergence errors over the entire computational domain. In Figures~\ref{Fig:num3-2} -- \ref{Fig:num3-3}, except for the divergence errors $\log_{10}(h_i|\nabla\cdot \mathbf{B}|_{i,{\rm T}}/|\mathbf{B}_i|)$, the profiles and amplitudes of the primitive variables produced by the EMG-N2 and EMG-10 schemes show no obvious visible differences and closely match those produced by the MG method. The minor discrepancies in the magnetic field component $B^1$ between the EMG and MG methods may arise from their different magnetic field evolution schemes. Compared with the Dedner and CG methods, our EMG-N2 scheme effectively suppresses the divergence errors $\log_{10}(h_i|\nabla\cdot \mathbf{B}|_{i,{\rm T}}/|\mathbf{B}_i|)$, and the EMG-10 scheme further reduces these errors to values below $-7$. In Figure~\ref{Fig:num3-4}, we show the numerical results obtained with the EMG-N2 scheme using $1792\times 112$ particles. As shown in this Figure, the numerical results for $B^1$ are improved to some extent at this higher resolution, yet the amplitudes of these spikes in the $B^1$ profile do not decrease significantly. In Figure~\ref{Fig:num3-5}, we plot the time evolution of $\max_i(|V\nabla\cdot \mathbf{B}|_{i,{\rm T}})$ and $\max_i(|V\nabla\cdot \mathbf{B}|_{i,{\rm E}})$ computed with the EMG-N2 scheme over the interval $[0, 0.2]$. The amplitude of $\max_i(|V\nabla\cdot \mathbf{B}|_{i,{\rm T}})$ remains below $2.0\times10^{-6}$ and $\max_i(|V\nabla\cdot \mathbf{B}|_{i,{\rm E}})$ is maintained at machine precision throughout the entire evolution.

\subsection{Advection of a field loop}
\label{sec:num4}
In this subsection we present results for the advection of a magnetic field loop, a canonical test designed to validate a solver's ability to eliminate divergence errors while quantifying its inherent numerical dissipation. The problem is defined over a periodic square domain with prescribed initial flow and magnetic field conditions. Following \citet{Hopkins2016a}, inside a circle of radius $R=\sqrt{x^2+y^2}<0.3$ around the geometric center, we set $(\rho, B^1,B^2)=(2,B_0y/R,-B_0x/R)$ with $B_0=10^{-3}$. Outside this circle, we set $(\rho, B^1,B^2)=(1,0,0)$. In the entire square domain, we set $(P_{\rm gas},v^1,v^2)=(1,2,0.5)$, and $\gamma = 5/3$. 

\begin{figure*}[!tp] 
\centering
\includegraphics[width=1.0\linewidth]{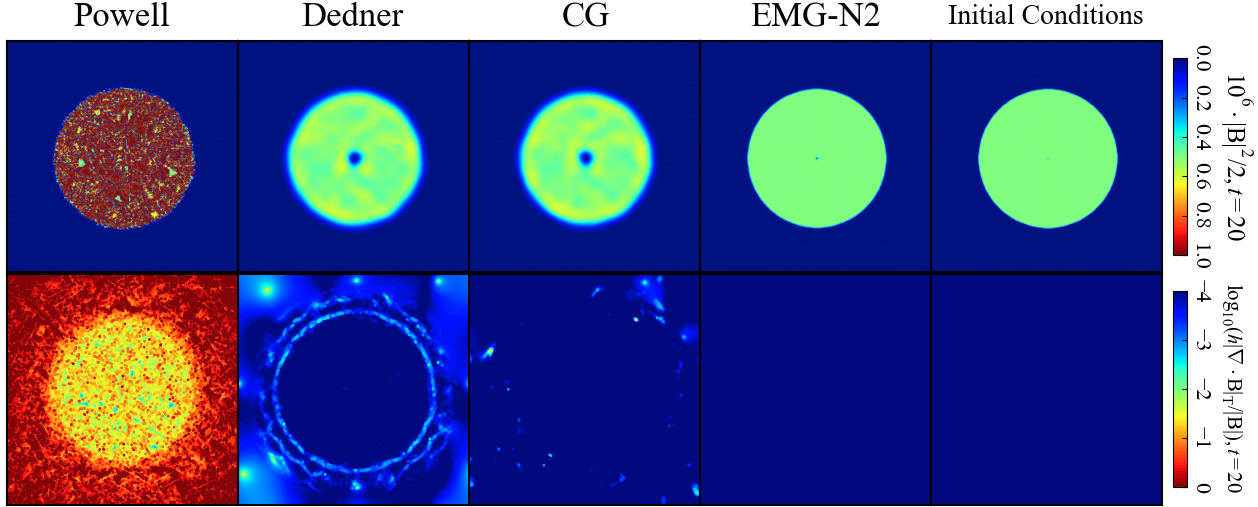}
\caption{{Advection of a field loop. The end column is the initial state, other four columns show the results at $t = 20$. We compare four schemes: EMG-N2, CG, Dedner, Powell as labelled (right-to-left). The ideal numerical solution should maintain a perfectly circular profile, with its size and amplitude identical to those of the initial condition. Each column shows a map of magnetic pressure $10^6{\mathbf B}_i^2/2$ (up), and the map of the divergence error $\log_{10}(h_i|\nabla\cdot \mathbf{B}|_{i,{\rm T}}/|\mathbf{B}_i|)$ (bottom), with values following the color bar. All test runs employ $256^2$ particles. 
 }}
\label{Fig:num4-1}
\end{figure*}

\begin{figure*}[!tp]
\centering
\includegraphics[width=1.\linewidth]{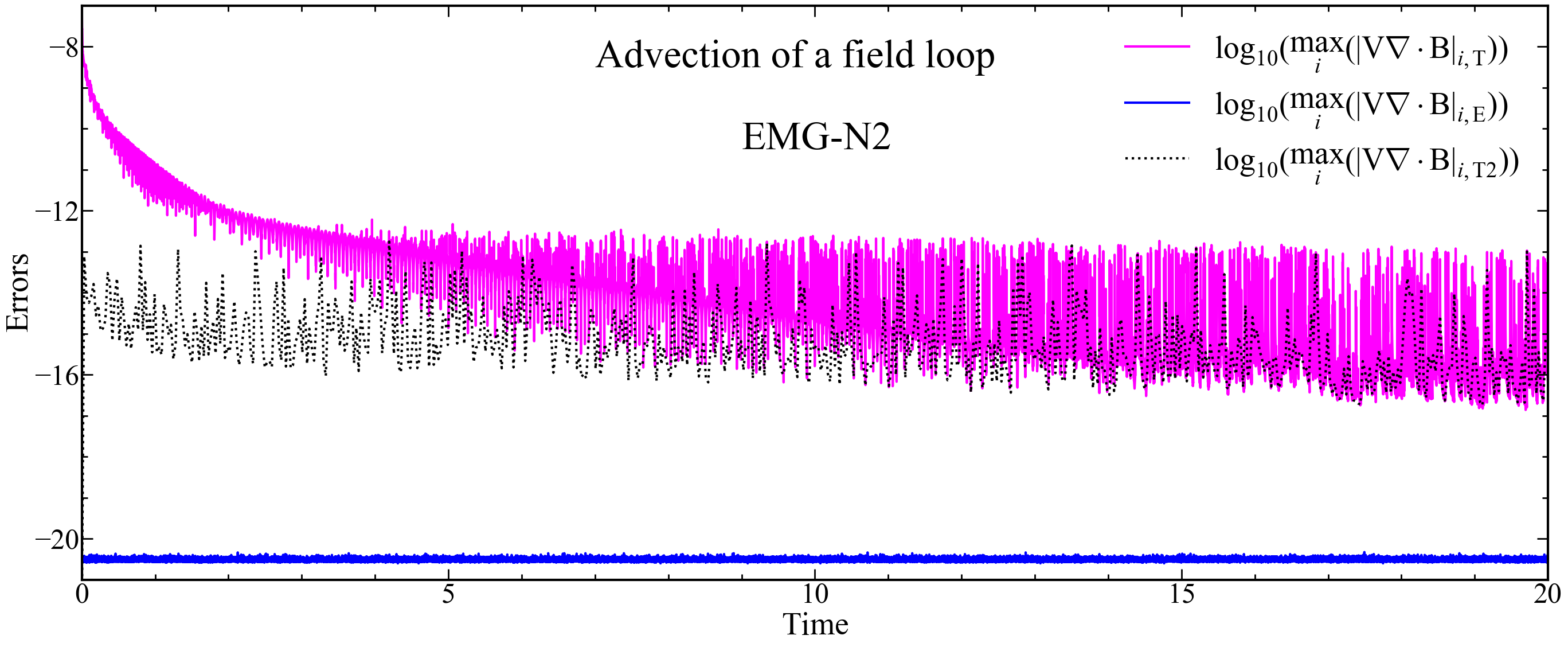}
\caption{{ Advection of a field loop. We present the time evolution of $\log_{10}(\max_i(|V\nabla\cdot \mathbf{B}|_{i,{\rm T}}))$ and $\log_{10}(\max_i(|V\nabla\cdot \mathbf{B}|_{i,{\rm E}}))$ for the field loop advection test obtained with the EMG-N2 scheme over the time interval $[0, 20]$.}}
\label{Fig:num4-2}
\end{figure*}
The magnetic field loop advection test is a rigorous test to simultaneously evaluate magnetic divergence control and numerical dissipation, and an ideal solver ought to preserve the circular magnetic loop profile in both scale and amplitude over long-term advection. We perform this test using the EMG-N2 scheme. In Figure~\ref{Fig:num4-1}, we show the magnetic pressure and divergence error obtained by the EMG-N2, CG, Dedner, and Powell methods. The EMG-N2 scheme perfectly retains the original circular morphology of magnetic pressure, and the corresponding divergence errors $\log_{10}(h_i|\nabla\cdot \mathbf{B}|_{i,{\rm T}}/|\mathbf{B}_i|)$ are suppressed to below $-4$ at time $t = 20$. In contrast, the CG and Dedner schemes exhibit obvious magnetic pressure decay or amplification, stemming from their residual divergence errors. Similarly, small numerical noise, together with unconstrained magnetic divergence errors, corrupts the solution of the Powell scheme.

In Figure~\ref{Fig:num4-2}, we plot the time evolution of $\log_{10}(\max_i(|V\nabla\cdot \mathbf{B}|_{i,{\rm T}}))$ and $\log_{10}(\max_i(|V\nabla\cdot \mathbf{B}|_{i,{\rm E}}))$ obtained by the EMG-N2 scheme over the interval $[0, 20]$. The label of $\log_{10}(\max_i(|V\nabla\cdot \mathbf{B}|_{i,{\rm T}}))$ corresponds to the case where the initial iteration values in Equation~(\ref{eq:3.7}) are set to $0$ at the first two time steps, while $\log_{10}(\max_i(|V\nabla\cdot \mathbf{B}|_{i,{\rm T2}}))$ denotes the case where the initial iteration values in Equation~(\ref{eq:3.7}) are prescribed using solutions from Equation~(\ref{eq:linear}) at the first two time steps. Figure~\ref{Fig:num4-2} shows that the divergence error $\max_i(|V\nabla\cdot \mathbf{B}|_{i,{\rm T}})$ decreases rapidly and remains below $10^{-12}$ over the time interval $[3, 20]$. As expected, the magnitudes of $\max_i(|V\nabla\cdot \mathbf{B}|_{i,{\rm T2}})$ with precisely assigned initial iteration values remain below $10^{-12}$ over the entire time interval $[0, 20]$. The magnitudes of $\max_i(|V\nabla\cdot \mathbf{B}|_{i,{\rm E}})$ are maintained at machine precision. These results demonstrate that our EMG scheme is robust and effectively controls divergence errors. This indicates that for this magnetic field loop advection test, our chosen iterative initial value given by Equation~(\ref{eq:3.15}) provides an effective prediction for the solution to Equation~(\ref{eq:linear}).

\subsection{2D Orszag-Tang vortex}
\label{sec:num5}
In this subsection we investigate the 2D Orszag-Tang vortex test \citep{Orszag1979}, which is solved within a doubly periodic square computational domain. We set initial primitive variables to $\rho = {25}/{(36\pi)}$, $P_{\rm gas} = {5}/{(12\pi)}$, $(v^1,v^2) = \{ -\sin(2\pi y), \sin(2\pi x) \}$, and $(B^1,B^2) = \{ -\sin(2\pi y)/\sqrt{4\pi}, \sin(4\pi x)/\sqrt{4\pi} \}$ with $\gamma = 5/3$. 

\begin{figure*}[!tp] 
\centering
\includegraphics[width=1.0\linewidth]{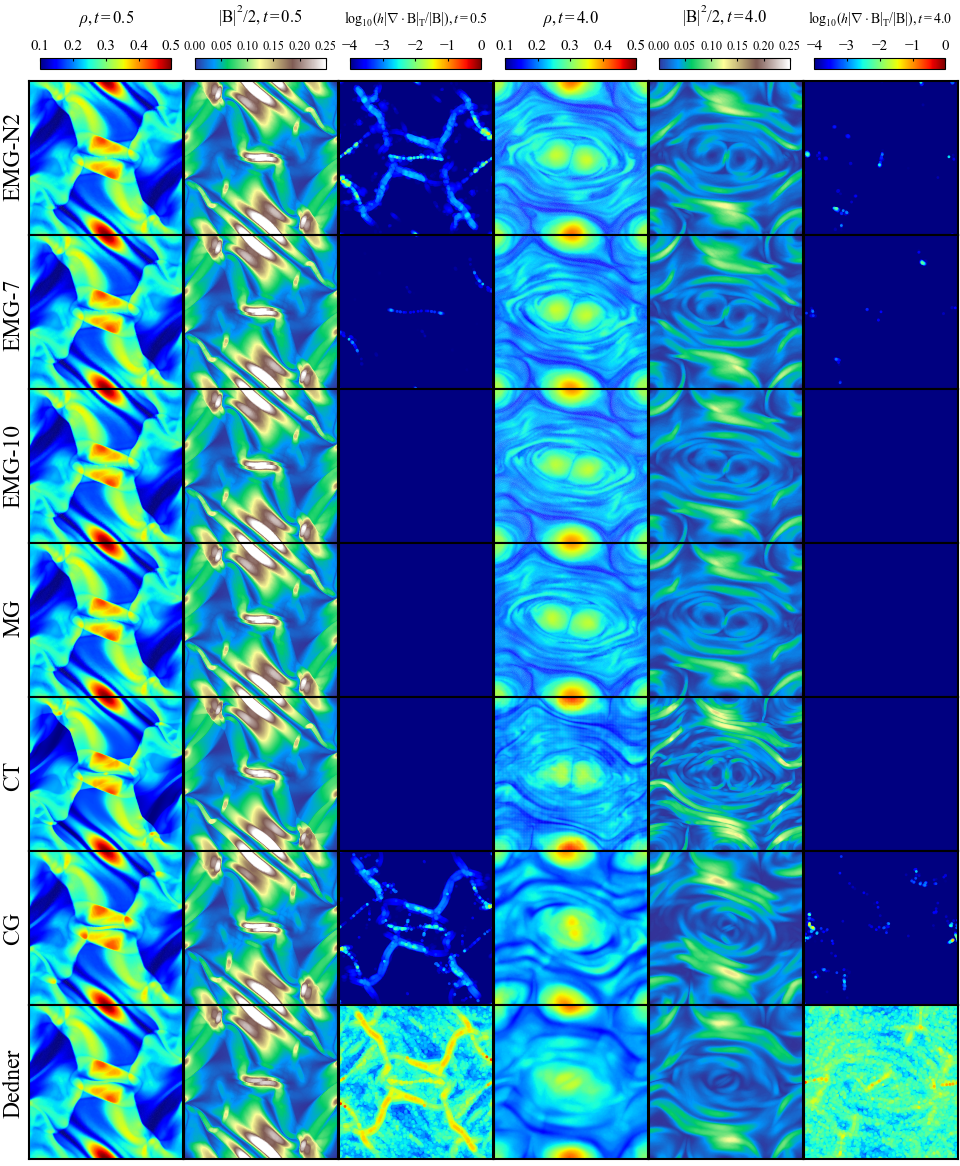}
\caption{{2D Orszag-Tang vortex. For each column, we compare seven methods: EMG-N2, EMG-7, EMG-10, MG, CT, CG, and Dedner, as labelled (top-to-bottom). Each set of three columns shows the density (left), magnetic pressure (middle) and the map of the divergence error $\log_{10}(h_i|\nabla\cdot \mathbf{B}|_{i,{\rm T}}/|\mathbf{B}_i|)$ (right), with values following the colorbar. All runs contain $256^2$ particles or grids. The results in the left three columns are at $t = 0.5$ and those in the right three columns are at $t = 4.0$. 
 }}
\label{Fig:num5-1}
\end{figure*}

\begin{figure*}[!tp] 
\centering
\includegraphics[width=0.9\linewidth]{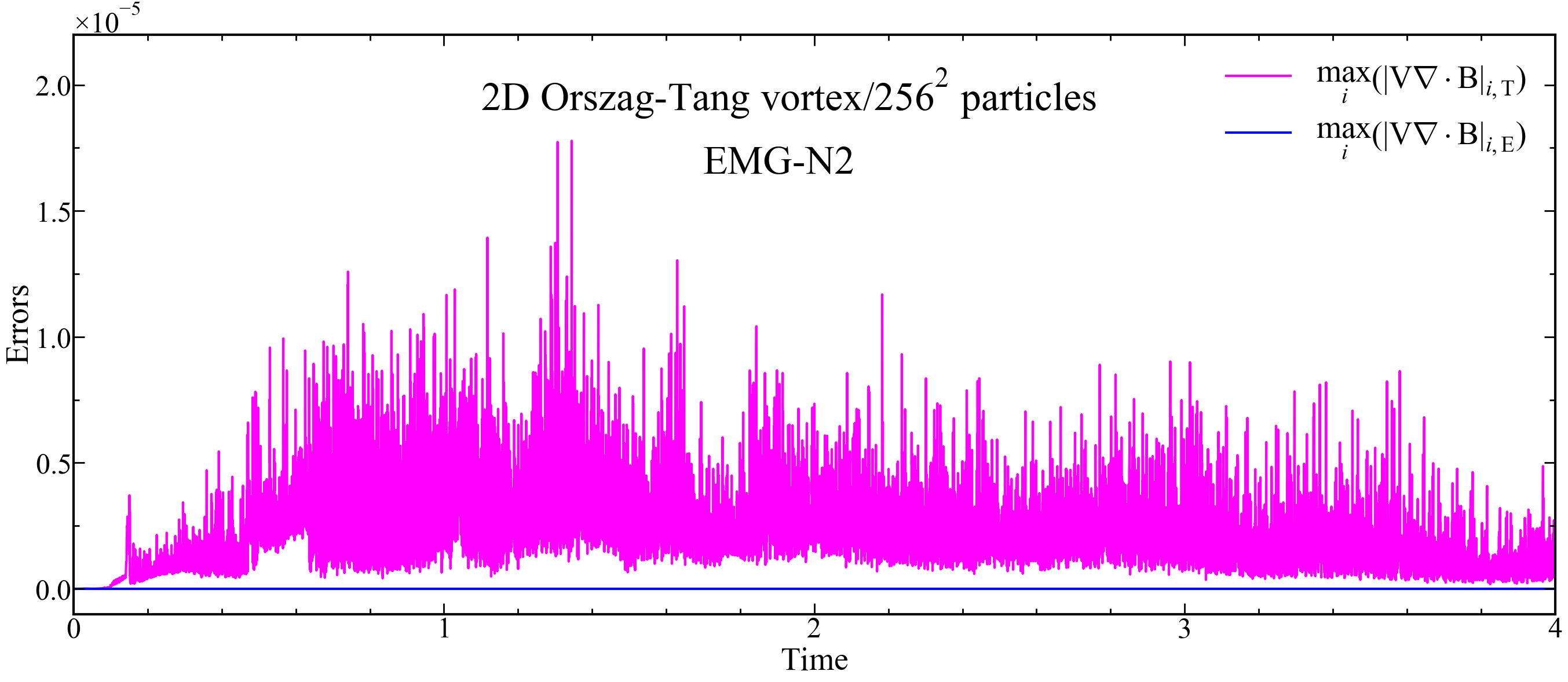}
\caption{{2D Orszag-Tang vortex. We present the time evolution of $\max_i(|V\nabla\cdot \mathbf{B}|_{i,{\rm T}})$ and $\max_i(|V\nabla\cdot \mathbf{B}|_{i,{\rm E}})$ for 2D Orszag-Tang vortex computed with the EMG-N2 scheme over the time interval $[0, 4.0]$. 
 }}
\label{Fig:num5-2}
\end{figure*}

\begin{figure*}[!tp]
\centering
  \includegraphics[width=1.0\linewidth]{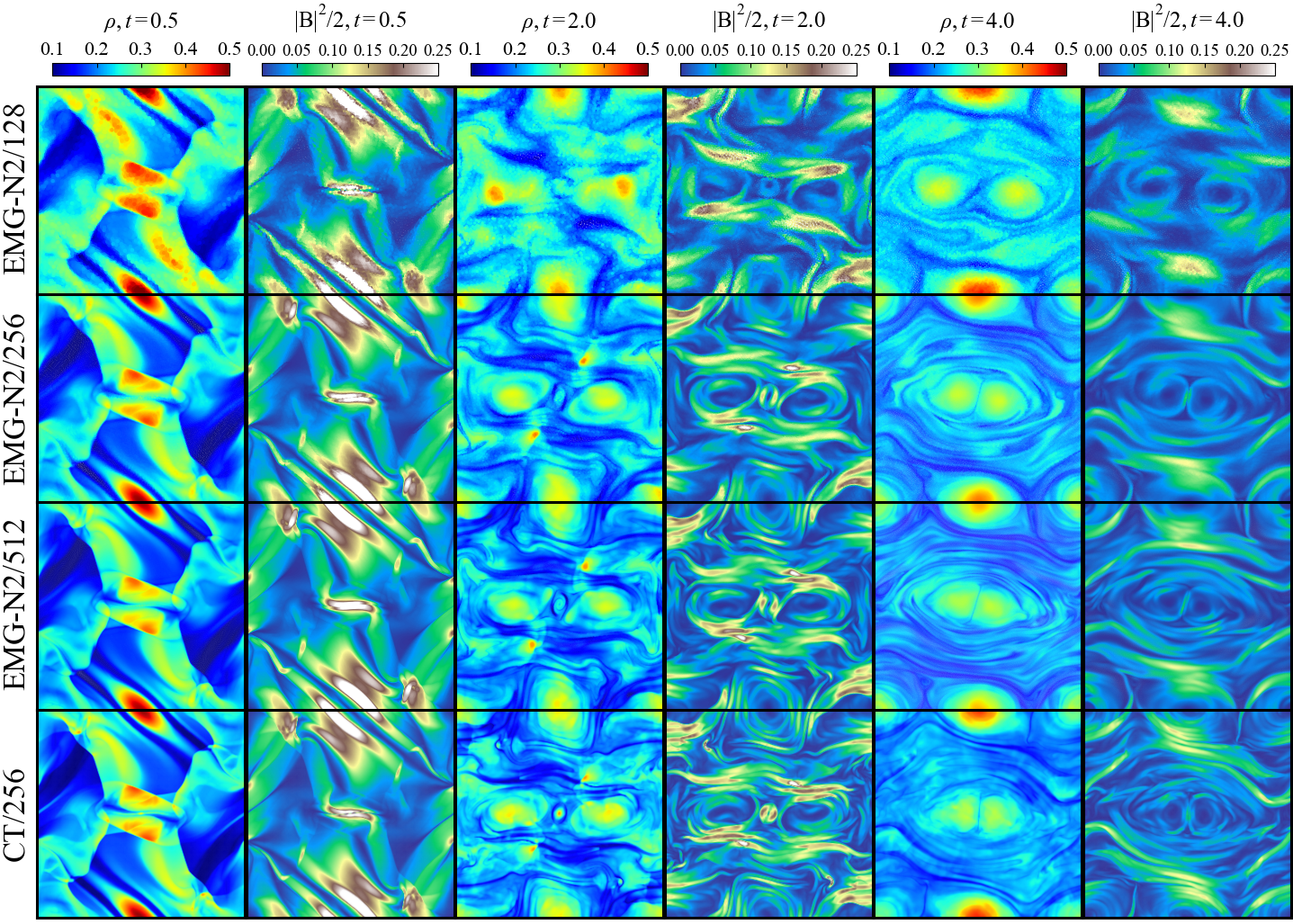}
  \caption{{2D Orszag-Tang vortex. We present the EMG method at three resolutions: EMG-N2/128 ($128^2$ particles), EMG-N2/256 ($256^2$ particles), and EMG-N2/512 ($512^2$ particles) and CT/256 ($256^2$ grids), from top to bottom. Each set of two columns presents density (left) and magnetic pressure (right), respectively. The results are shown at $t=0.5$  (left), $t=2.0$  (middle), and $t=4.0$  (right).
  }}
  \label{Fig:num5-3}
\end{figure*}

\begin{figure*}[!tp]
\centering
\includegraphics[width=0.9\linewidth]{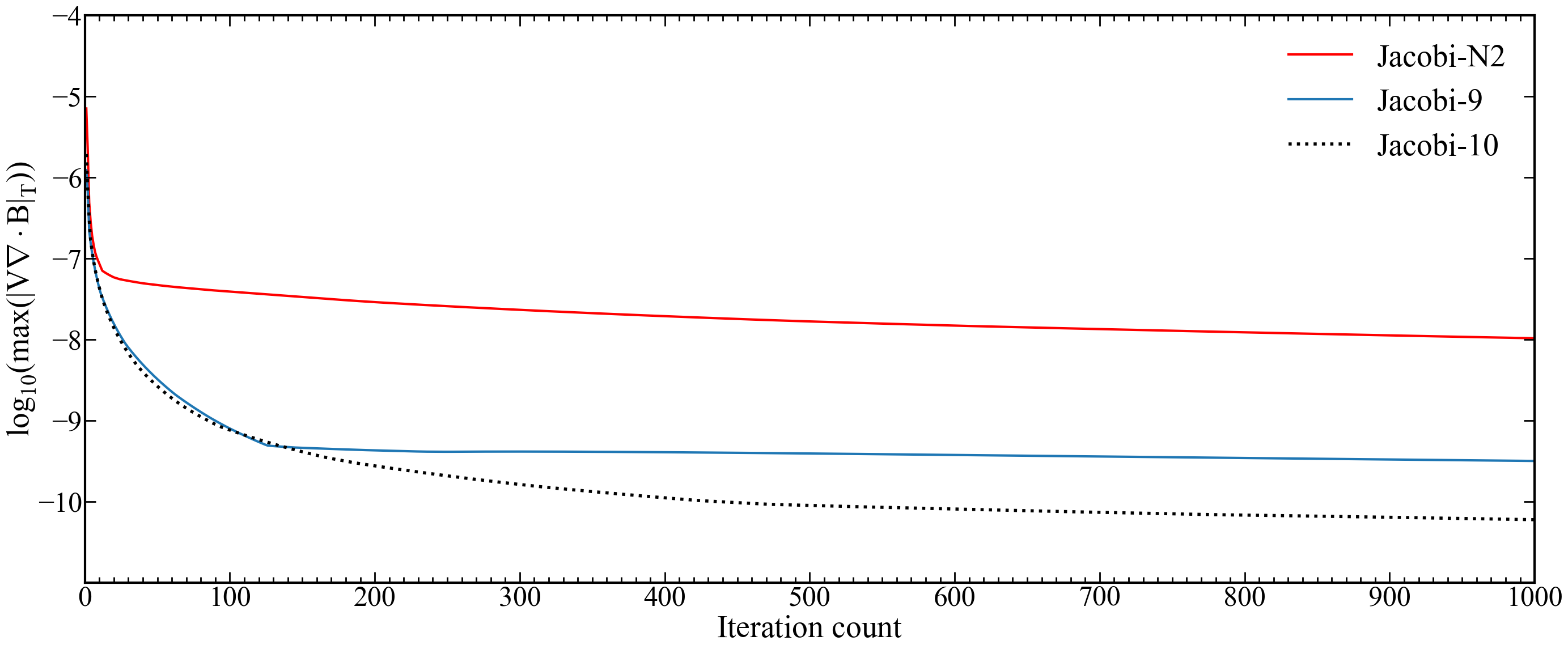}
\caption{{For the 2D Orszag-Tang vortex test with $256^2$ particles, we show $\log_{10}(\max_i(|V\nabla\cdot\mathbf{B}|_{i,\mathrm{T}}))$ versus Jacobi iteration number at $t=1.0$, with EMG-N2 (red solid line), EMG-9 (blue solid line), and EMG-10 (black dashed line) as the base schemes.
}}
\label{Fig:num5-4}
\end{figure*}

The 2D Orszag-Tang vortex involves strong nonlinear coupling between fluid flow and the magnetic field and often serves as a test for examining the scheme’s divergence error suppression capability. As shown in Figure~\ref{Fig:num5-1}, all methods produce qualitatively consistent density and magnetic pressure distributions at the early time $t = 0.5$, whereas clear discrepancies emerge at $t=4.0$. The results obtained with the Dedner scheme suffer from severe numerical dissipation, which smears out small-scale structures. The CG method reduces magnetic divergence errors by several orders of magnitude relative to the Dedner scheme, but it fails to preserve the long-term accuracy of numerical solutions. In contrast, our EMG-N2, EMG-7 and EMG-10 schemes produce favorable density and magnetic pressure morphologies that agree well with those of the MG method and grid-based CT reference solutions from {\footnotesize ATHENA} using a third-order scheme \citep{Stone2020}. In Figure~\ref{Fig:num5-2}, we present the time evolution of $\max_i(|V\nabla\cdot \mathbf{B}|_{i,{\rm T}})$ and $\max_i(|V\nabla\cdot \mathbf{B}|_{i,{\rm E}})$ obtained with the EMG-N2 scheme using $256^2$ particles over the time interval $[0, 4.0]$. The amplitude of $\max_i(|V\nabla\cdot \mathbf{B}|_{i,{\rm T}})$ remains below $2.0\times10^{-5}$ and $\max_i(|V\nabla\cdot \mathbf{B}|_{i,{\rm E}})$ is maintained at machine precision throughout the entire evolution. 

Figure~\ref{Fig:num5-3} presents the density and magnetic pressure patterns obtained with our EMG-N2 scheme at three particle resolutions (EMG-N2/128 uses $128^2$ particles, EMG-N2/256 uses $256^2$ particles, EMG-N2/512 uses $512^2$ particles), together with the CT method (CT/256 uses $256^2$ grids) as reference solutions. For the three resolutions $128^2$, $256^2$, and $512^2$, the $N_{\rm NGB}$ values are set to $10$, $20$, and $40$ in our EMG-N2 scheme, respectively. EMG-N2/128 captures the overall large-scale structure but lacks fine turbulent filaments; as particle resolution increases to $256^2$ and $512^2$, progressively richer small-scale flows are resolved, and the patterns closely match those of CT/256 at $t = 0.5, 2.0,$ and $4.0$. Our EMG-N2 scheme demonstrates excellent consistency across different resolutions and captures the contours and key features of the CT/256 results at different time instances. The resolution study confirms that our EMG method remains robust with increasing resolution in this nonlinearly coupled test case. This indicates that our EMG method provides a reliable, low-dissipation, and long-term stable meshless solver for MHD simulations. In Figure~\ref{Fig:num5-4}, we show $\log_{10}(\max_i(|V\nabla\cdot\mathbf{B}|_{i,\mathrm{T}}))$ versus the Jacobi iteration number at $t = 1.0$, with EMG-N2, EMG-9, and EMG-10 as the base schemes. The value of $\max_i(|V\nabla\cdot\mathbf{B}|_{i,\mathrm{T}})$ decreases rapidly in the early stage of the iteration. Furthermore, we find that the relation between $\max_i(|V\nabla\cdot\mathbf{B}|_{i,\mathrm{T}})$ and the Jacobi iteration count is not an isolated algebraic problem. That is, the convergence behavior of the Jacobi iteration also depends on the accuracy of the evolved Orszag-Tang vortex at the current state and the quality of the iterative initial value.

\begin{table*}[t]
\centering
\begin{tabular}{|c|c|c|c|c|c|c|c|}
\hline
scheme & EMG-N2 & EMG-6 & EMG-7 & EMG-8 & EMG-9 & EMG-10 & MG \\
\hline
$\max_i(|V\nabla\cdot \mathbf{B}|_{i,{\rm T}})$& 1.8$\times 10^{-5}$ & $10^{-6}$ & $10^{-7}$ & $10^{-8}$ & $10^{-9}$ & $10^{-10}$ & $10^{-16}$  \\
\hline
Average iteration count & 2 & 3.30  & 7.76  & 24.51 & 98.71 & 446.34  &  - \\
\hline
\makecell{Multithreaded code\\ CPU time (s)} & 641 & 642 & 653 & 755 & 1032 & 2211 & 3010\\
\hline
\end{tabular}
\caption{2D Orszag-Tang vortex. We present the average iteration count and CPU time obtained with different EMG schemes. }
\label{Tab:num5-1}
\end{table*}

Based on the numerical results in Subsections~\ref{sec:num1} -- \ref{sec:num5}, we find that the EMG-N2 scheme works well for these tests. We further investigate the relationship between the average number of iterations (total iteration count / total time steps) and CPU time for the EMG schemes. We evolve the 2D Orszag-Tang vortex with $256^2$ particles over the time interval $[0,1.0]$. The EMG scheme is implemented using a shared-memory multithreaded code, with $64$ cores employed. In Table~\ref{Tab:num5-1}, we present the average iteration count and CPU time obtained with different schemes. Table~\ref{Tab:num5-1} shows that our EMG scheme can effectively reduce the divergence error through iterative corrections. The EMG-7 scheme requires only $7.76$ average iterations to suppress the divergence error below $10^{-7}$, with nearly no increase in CPU time compared with the EMG-N2 scheme. Although the EMG-9 scheme demands an average of $98.71$ iterations and yields a $61\%$ increase in CPU time relative to the EMG-N2 scheme, it constrains the divergence error below $10^{-9}$. The EMG-10 scheme reduces the divergence error by one order of magnitude compared with the EMG-9 scheme, at the cost of doubling the computational overhead. The MG scheme solves Equation~(\ref{eq:linear}) exactly, constraining the divergence error down to round-off precision, yet it incurs the largest computational cost among the schemes compared in Table~\ref{Tab:num5-1}. Therefore, considering both the level of divergence error suppression and computational efficiency, EMG-9 achieves the best overall performance. We adopt the EMG-9 scheme for all subsequent numerical experiments.

\subsection{Magnetized blast wave and magnetic rotor}
\label{sec:num6}
We proceed to two additional 2D tests defined on unit periodic domains: the strongly magnetized blast wave and magnetic rotor problems. The initial setup for the magnetized blast wave follows the configuration proposed by \citet{Hopkins2016a}: $\gamma = 5/3$, density $\rho = 1$, velocity $(v^1,v^2) = (0, 0)$ and $(B^1,B^2) =  (1/\sqrt{2}, 1/\sqrt{2} )$. The domain center is taken as the origin, with gas pressure $P_{\rm gas} = 10$ for $r < 0.1$, $r = \sqrt{x^2+y^2}$, otherwise $P_{\rm gas} = 0.1$. The magnetic rotor test was originally proposed by \citet{Balsara1999}, and has since become a widely adopted standard test case for two-dimensional MHD simulations. We initialize a 2D domain with $\gamma = 7/5$, gas pressure $P_{\rm gas}=1$, and $(B^1,B^2)=(5/\sqrt{4\pi},0)$. The origin is set at the center of the domain and there are density $\rho=10$ and velocity $(v^1,v^2)=(-2y/r_0,2x/r_0)$ for $r<r_0=0.1$; $\rho=1+9f(r)$ and $(v^1,v^2)=\{-2yf(r)/r,2xf(r)/r\}$ with $f(r)=(r_1-r)/(r_1-r_0)$ for $r_0<r<r_1=0.115$, otherwise $\rho=1$ and $(v^1,v^2)=(0,0)$, in the region of  $r=\sqrt{x^2+y^2}$. 

\begin{figure*}[!tp] 
\centering
\includegraphics[width=1.0\linewidth]{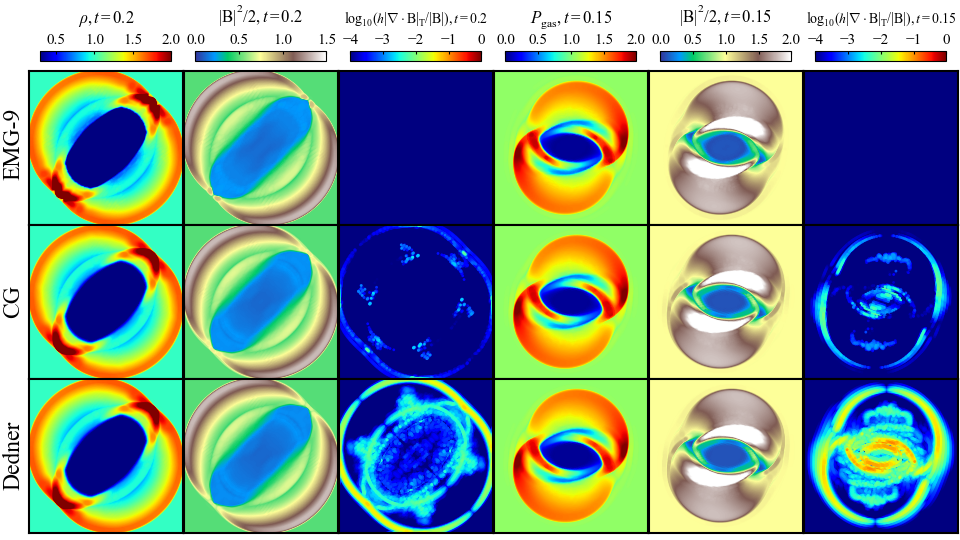}
\caption{{MHD blast wave at time $t=0.2$ (left three columns) and MHD rotor at time $t = 0.15$ (right three columns). For each column, we compare three methods: EMG-9, CG, Dedner, as labelled (top-to-bottom). Each set of three columns shows a map of a fluid quantity (left), magnetic pressure (middle) and the map of the divergence error $\log_{10}(h_i|\nabla\cdot \mathbf{B}|_{i,{\rm T}}/|\mathbf{B}_i|)$ (right), with values following the color bar. All runs here have $256^2$ particles.
Left: MHD blast wave, showing density (the first column). 
Right: MHD rotor, showing gas pressure (the fourth column). 
  }}
\label{Fig:num6-1}
\end{figure*}

The magnetized blast wave and magnetic rotor tests constitute rigorous test cases for evaluating numerical schemes under extreme initial conditions. We compare the numerical results of our EMG-9 scheme against the CG and Dedner schemes for both tests. Figure~\ref{Fig:num6-1} shows the corresponding numerical patterns of density, thermal gas pressure, magnetic pressure, and divergence errors obtained with these three methods. The results demonstrate that our EMG method keeps the divergence error $\log_{10}(h_i|\nabla\cdot \mathbf{B}|_{i,{\rm T}}/|\mathbf{B}_i|)<-4$ under two extreme initial conditions. Our EMG method also maintains the divergence-free constraint $\max_i(|V\nabla\cdot \mathbf{B}|_{i,{\rm E}})=0$ at machine precision (not shown here). These two extreme-case tests further demonstrate that our EMG method retains low numerical dissipation and robust divergence control even in the presence of strong flow discontinuities and large velocity shear.

\subsection{Magnetorotational instability}
\label{sec:num7}
We proceed to examine the magnetorotational instability (MRI), which serves as an essential test problem for astrophysical numerical studies \citep[e.g.,][]{Balbus1991,Balbus1998,Guan2008}. The MRI setup adopts a 2D axisymmetric shearing box domain, $-0.5<x<0.5$ and $-0.5<z<0.5$. Following \citet{Hopkins2016a}, we initialize the density field with $\rho=1$, pressure $P_{\rm gas}=1$, velocity $(v^1,v^2,v^3)=(\delta v,-qx,\delta v)$ and magnetic field $(B^1,B^2,B^3)=(0,0,B_{0}\sin(2\pi x))$, where $q =3/2$ and  $B_0=\sqrt{15}/(8\pi m)$ with the mode number $m=4$. The velocity $\delta v \in[-0.005,0.005]$ is randomly generated. To capture rotational disk dynamics, supplementary source terms accounting for Coriolis and centrifugal forces are introduced into the momentum equation, formulated as $D(\rho \mathbf{v})/Dt = -2(\Omega\hat{z})\times(\rho \mathbf{v}) + 2\rho q \Omega^2x\hat{x}$. Periodic boundary conditions are imposed on all flow variables, except for $v^2$ in $x$-direction. Specifically, $v^2(x,z)=v^2(x+ n_x L_x,z+ n_z L_z) + n_x q \Omega L_x$, the angular speed $\Omega = 1$. 

\begin{figure*}[!tp] 
\centering
\includegraphics[width=1.0\linewidth]{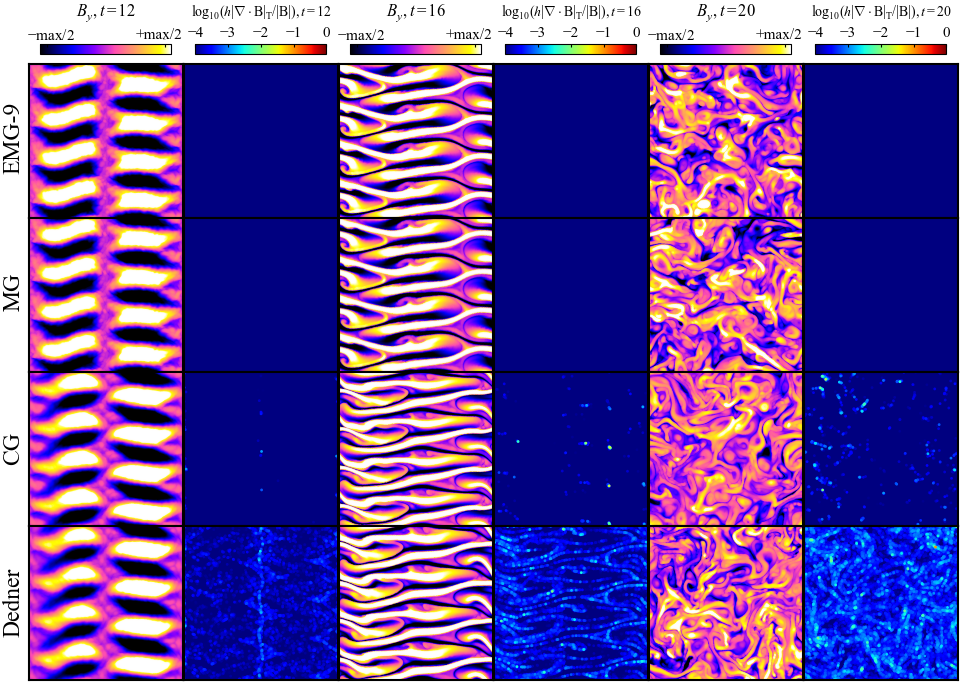}
\caption{{Magnetorotational instability (MRI). For each column, we compare four methods: EMG-9, MG, CG, Dedner, as labelled (top-to-bottom). Each pair of columns shows the azimuthal/toroidal component $B_y$ of the magnetic field (left), and the map of the divergence error $\log_{10}(h_i|\nabla\cdot \mathbf{B}|_{i,{\rm T}}/|\mathbf{B}_i|)$ (right), with values following the colorbar, where `max' represents its maximum absolute value. All runs here have $256^2$ particles.
Left: showing the results at $t = 12$. 
Middle: showing the results at $t = 16$. 
Right: showing the results at $t = 20$. 
}}
\label{Fig:num7-1}
\end{figure*}

\begin{figure*}[!tp]
\centering
\includegraphics[width=1.0\linewidth]{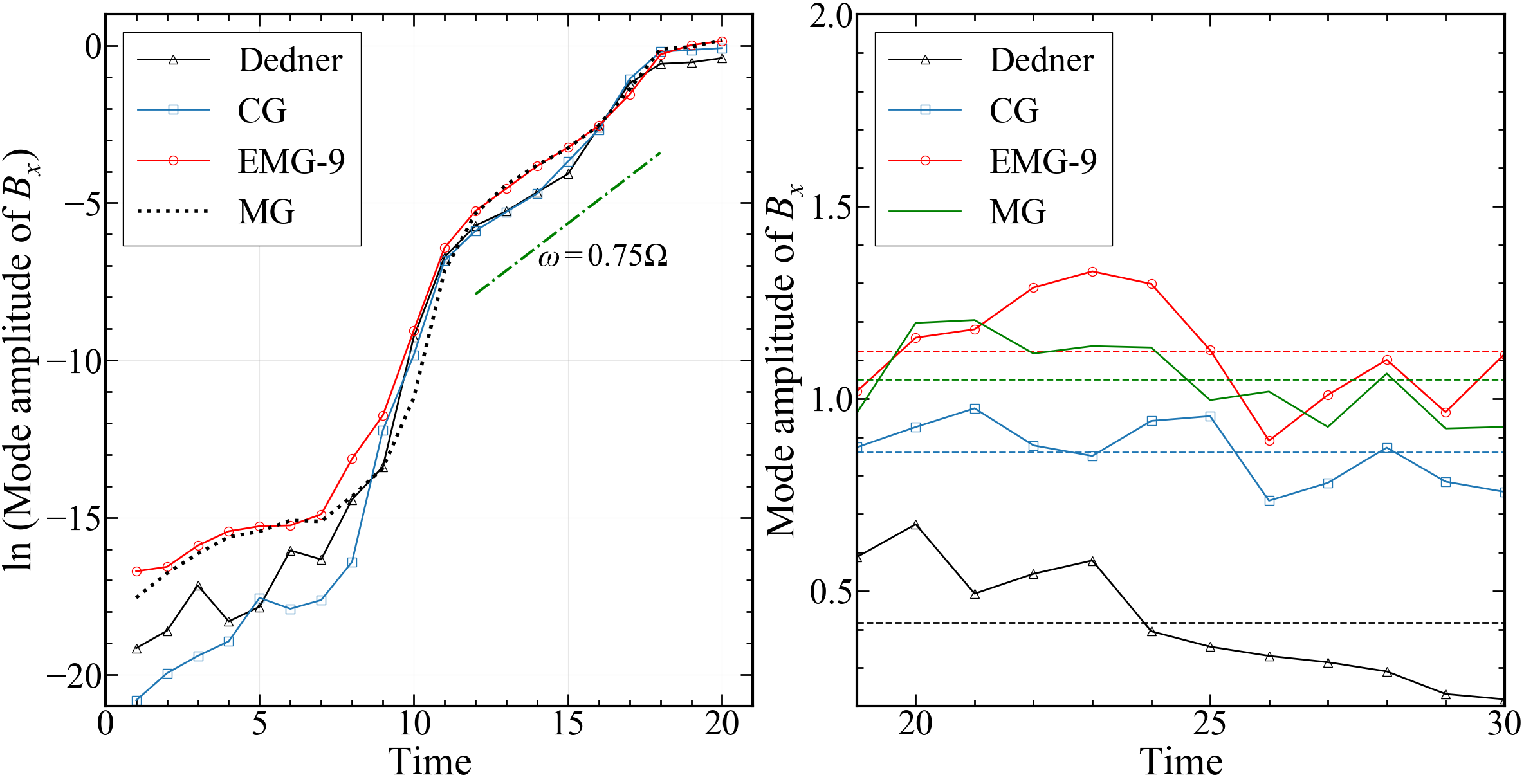}
\caption{{ Magnetorotational instability (MRI). We present the time evolution of $k_z= 2\pi/L_z$ Fourier components of the radial magnetic field $B_x$. Left: logarithmic amplitude evolution; the green dot-short-dashed line indicates the linear growth rate $\omega = 0.75 \Omega$. Right: modal amplitude in the saturated interval $t\in[19,30]$. Horizontal dashed lines denote the time-averaged saturation level for each scheme. Four divergence-control methods are compared: Dedner, CG, EMG-9, and MG. MG maintains divergence errors to round-off precision, while EMG-9 satisfies $\max_{i}(|V\nabla\cdot \mathbf{B}|_{i,\mathrm{T}})<10^{-9}$ over the entire evolution.}}
\label{Fig:num7-2}
\end{figure*}

\begin{figure*}[!tp]
\centering
\includegraphics[width=0.9\linewidth]{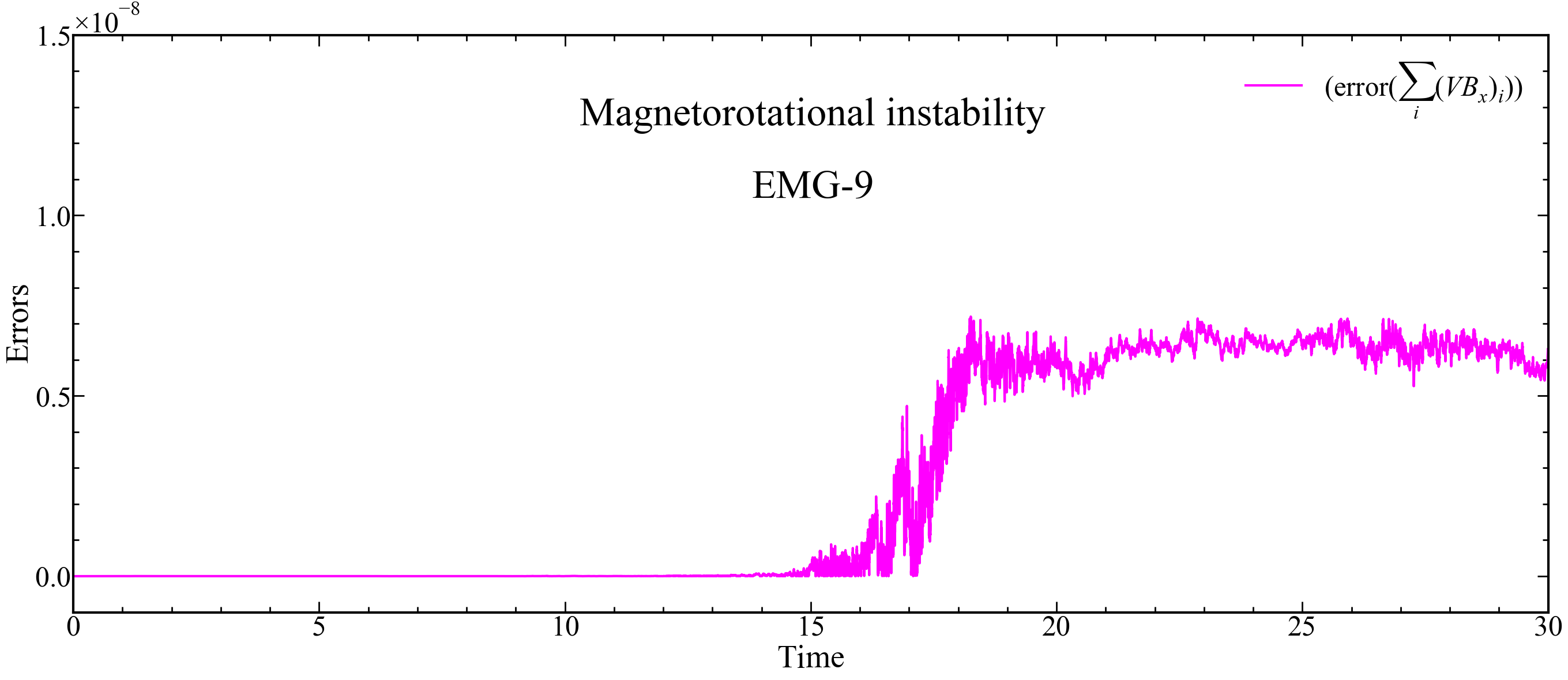}
\caption{{Magnetorotational instability (MRI). We present the time evolution of `$\mathrm{error}(\sum_i (V B_x)_i)$' for the MRI test obtained with the EMG-9 scheme over the time interval $[0, 30]$.}}
\label{Fig:num7-3}
\end{figure*}

In Figure~\ref{Fig:num7-1}, we present patterns of the toroidal magnetic field $B_y$ and the map of the divergence error $\log_{10}\big(h|\nabla\cdot\mathbf{B}|_\mathrm{T}/|\mathbf{B}|\big)$ at $t=12$, $16$, and $20$, spanning the transition, linear growth, and saturated phases of the MRI channel-mode test. Rows correspond to the four divergence-control methods: EMG-9, MG, CG, and Dedner. At $t=12$ and $t=16$, EMG-9 and MG produce well-defined channel structures with nearly negligible divergence residuals across the domain, consistent with their design targets: MG maintains $\nabla\cdot\mathbf{B}$ near machine precision, while EMG-9 keeps $\max_{i}(|V\nabla\cdot \mathbf{B}|_{i,\mathrm{T}})<10^{-9}$. Localized sparse divergence points appear for CG, whereas the Dedner scheme already develops widespread divergence noise correlated with the magnetic channel pattern in the linear regime. At $t=20$, the channel flow breaks down into saturated MHD turbulence. EMG-9 and MG retain extremely low divergence residuals across the turbulent domain, confirming their ability to control the divergence errors even under strong nonlinear interactions. The CG method exhibits an increased number of isolated divergence points in regions of sharp magnetic gradients. In contrast, the Dedner method shows connected divergence error structures in saturation. This coupled divergence contamination explains the secular decay of the MRI modal amplitude observed in the time-series plot: the dissipative cleaning operator continuously damps the physical channel mode and prevents a sustained turbulent equilibrium.

We interpolate the radial magnetic field component $B_x$ from irregularly distributed particles within the periodic unit-size domain onto a uniform $256^2$ cell-centered regular grid. The interpolation is performed at the centroid of each grid cell. After constructing the gridded $B_x$ field, we carry out a two-dimensional discrete Fourier transform. For the MRI channel mode with wavenumber $k_z=2\pi/L_z$, the modal amplitude is extracted as the magnitude of the corresponding Fourier coefficient of $B_x$. This amplitude is then recorded for subsequent analysis of linear growth and nonlinear saturation.

In Figure~\ref{Fig:num7-2}, we show the time evolution of the $k_z=2\pi/L_z$ Fourier amplitude of the radial magnetic field $B_x$ for the Dedner, CG, EMG-9, and MG methods. The left panel shows the time evolution of the natural logarithm of the Fourier amplitude of $B_x$ for the axisymmetric channel mode of MRI. All four schemes exhibit a linear growth rate close to $\gamma=0.75\,\Omega$ in the linear phase $(t\in[11,17])$, demonstrating consistent linear MRI dynamics for this sinusoidal $B_z$ configuration. The early-time fluctuations before $t\approx 8$ are attributed to initial transients and are excluded from growth-rate fitting. The right panel displays the modal amplitude in the saturated regime from $t=19$ to $t=30$. EMG-9 yields the largest saturated amplitude with stable quasi-stationary oscillations and no secular drift. MG also maintains a steady moderate saturated amplitude. CG produces a lower saturation level due to stronger numerical dissipation, while still avoiding long-term decay. In contrast, the Dedner scheme exhibits a clear secular decline of the modal amplitude after saturation, which arises from the additional dissipative nature of the divergence-cleaning term and indicates that a sustained nonlinear saturated state cannot be achieved. MG prioritizes rigorous roundoff-precision divergence control, while EMG-9 achieves lower dissipation and a higher saturated amplitude under a relaxed yet still very tight divergence bound; both avoid the secular dissipation inherent to the Dedner cleaning scheme. In Figure~\ref{Fig:num7-3}, we show the time evolution of `$\mathrm{error}(\sum_i (V B_x)_i)$' for the MRI test over the time interval $[0,30]$ using the EMG-9 scheme. The label `$\mathrm{error}(\sum_i (V B_x)_i)$' denotes the absolute value of the deviation of $\sum_i (V B_x)_i$ from the initial one. The value remains stably within a small range.

\subsection{3D Orszag-Tang vortex}
\label{sec:num8}

We further conduct the 3D Orszag-Tang vortex test to assess the performance of the EMG scheme. Following \citet{Helzel2011}, we set initial quantities on a 3D unit periodic box as $\rho = {25}/{(36\pi)}$, $P_{\rm gas} ={5}/{(12\pi)}$, $(v^1,v^2,v^3) = \{-[1+\epsilon_p\sin(2\pi z)]\sin(2\pi y),  [1+\epsilon_p\sin(2\pi z)]\sin(2\pi x), \epsilon_p\sin(2\pi z) \}$ and
\begin{equation}\notag
(B^1,B^2,B^3) = \left\{ -\frac{\sin(2\pi y)}{\sqrt{4\pi}}, \frac{\sin(4\pi x)}{\sqrt{4\pi}}, 0 \right\}.
\end{equation}
We adopt $\epsilon_{p} = 0.2$. The adiabatic index of gas is $\gamma = 5/3$. The value of $N_{\rm NGB}$ is set to $96$.

\begin{figure*}[!tp] 
\centering
\includegraphics[width=1.0\linewidth]{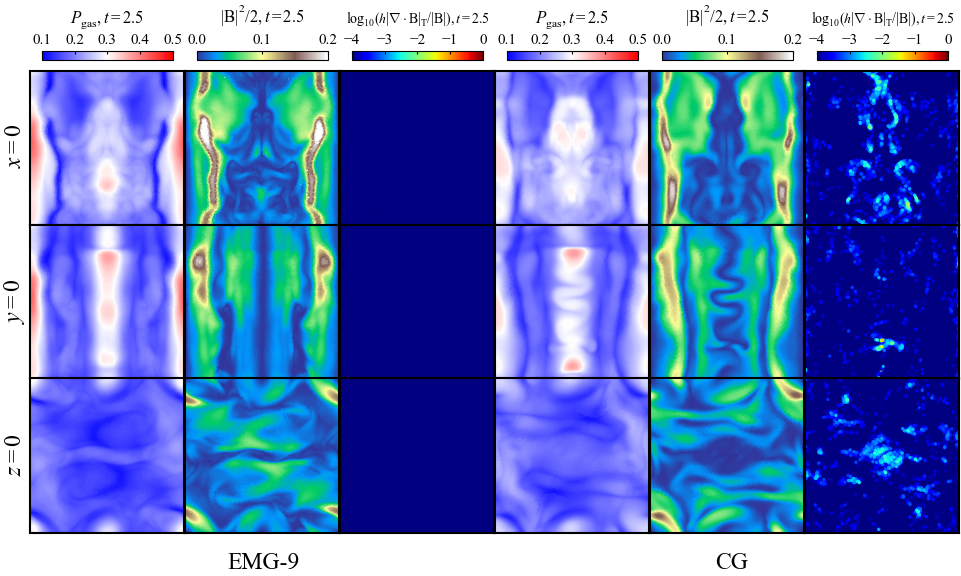}
\caption{{3D Orszag-Tang vortex at $t = 2.5$. We compare the EMG and CG schemes, as labelled (left-to-right). For each row, we show the gas pressure, magnetic pressure, and the map of the divergence error $\log_{10}(h_i|\nabla\cdot \mathbf{B}|_{i,{\rm T}}/|\mathbf{B}_i|)$ at three surfaces $x=0$, $y=0$, and $z=0$ as labelled (top-to-bottom). All runs here have $128^3$ particles.
 }}
\label{Fig:num8-1}
\end{figure*}

\begin{figure*}[!tp]
\centering
\includegraphics[width=0.9\linewidth]{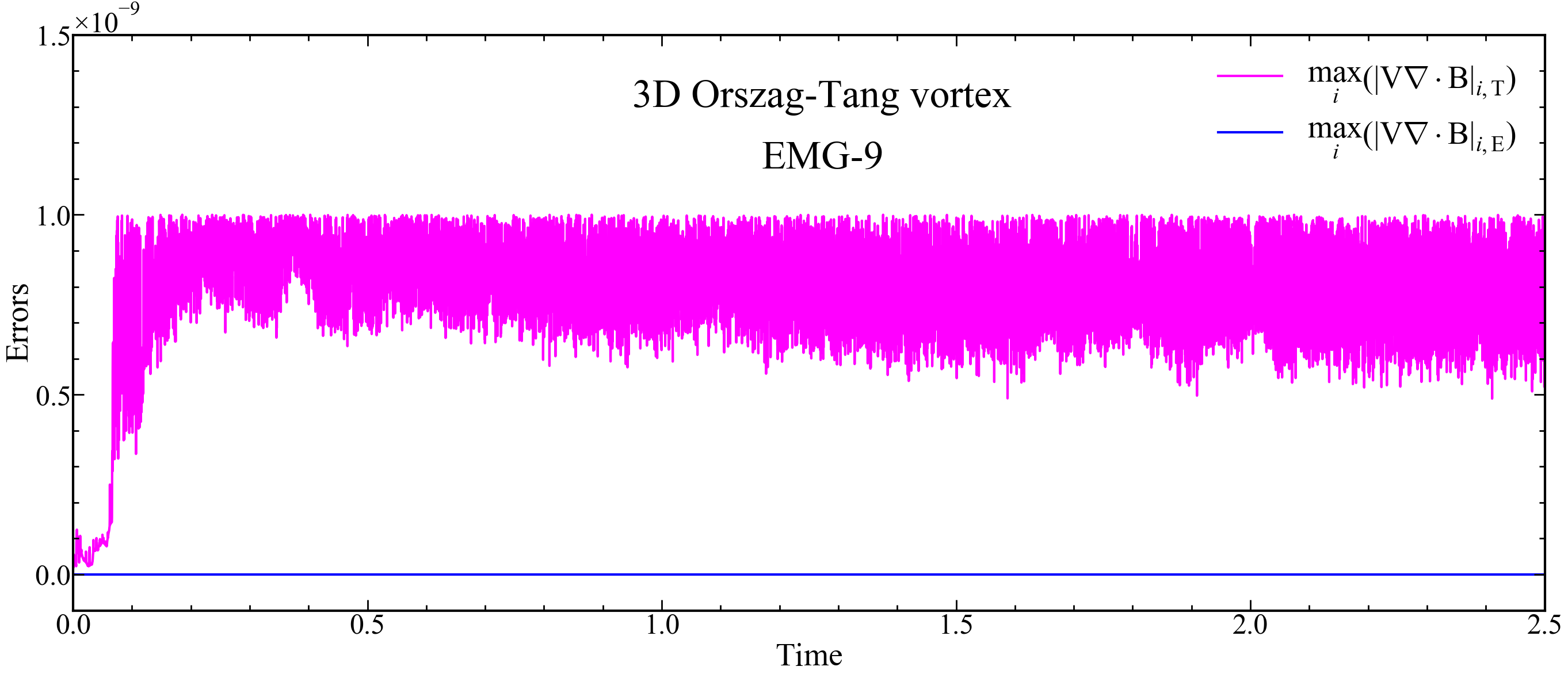}
\caption{{3D Orszag-Tang vortex. We present the time evolution of $\max_{i}(|V\nabla\cdot \mathbf{B}|_{i,{\rm T}})$ and $\max_{i}(|V\nabla\cdot \mathbf{B}|_{i,{\rm E}})$, for the 3D Orszag-Tang vortex obtained with the EMG-9 scheme over the time interval $[0, 2.5]$.}}
\label{Fig:num8-2}
\end{figure*}

We use the EMG-9 scheme to run the simulation with $128^3$ particles until $t = 2.5$. In Figure~\ref{Fig:num8-1}, we show the numerical patterns of gas pressure and magnetic pressure on the three surfaces $x = 0$, $y = 0$, and $z = 0$. The 3D Orszag-Tang vortex serves as a proper test for evaluating the divergence-error suppression capability of numerical schemes. Figure~\ref{Fig:num8-1} shows that on the $y=0$ plane at $t=2.5$, the magnetic pressure structure produced by our EMG scheme agrees with the numerical results of the MG scheme reported in \citet{Tu2026}. In contrast, the CG scheme produces tangled magnetic pressure structures accompanied by distorted gas pressure contours. In Figure~\ref{Fig:num8-2}, we present the time evolution of $\max_{i}(|V\nabla\cdot \mathbf{B}|_{i,{\rm T}})$ and $\max_{i}(|V\nabla\cdot \mathbf{B}|_{i,{\rm E}})$ obtained with the EMG-9 scheme over the interval $[0, 2.5]$. Specifically, our EMG scheme keeps the magnitude of the divergence error $\max_{i}(|V\nabla\cdot \mathbf{B}|_{i,{\rm T}})$ under $10^{-9}$ and maintains the divergence-free condition $\nabla \cdot \mathbf{B}_{i,\rm E} = 0$ to machine precision throughout the entire evolution. This test shows that our EMG scheme outperforms the CG scheme. This improvement stems from the EMG scheme’s superior capability to control divergence errors.

\subsection{3D MHD test with self-gravity: collapse of a rotating, magnetized core}
\label{sec:num9}
Finally, we investigate the collapse of a rotating, magnetized protostellar core, which is a difficult astrophysical test. The simulation is initialized with a slowly rotating gas sphere permeated by a weak magnetic field. Driven by self-gravity, the gas undergoes gravitational collapse; outflows and jets emerge near the core center shortly after one free-fall time.

\begin{figure*}[!tp]
\centering
\includegraphics[width=1.0\linewidth]{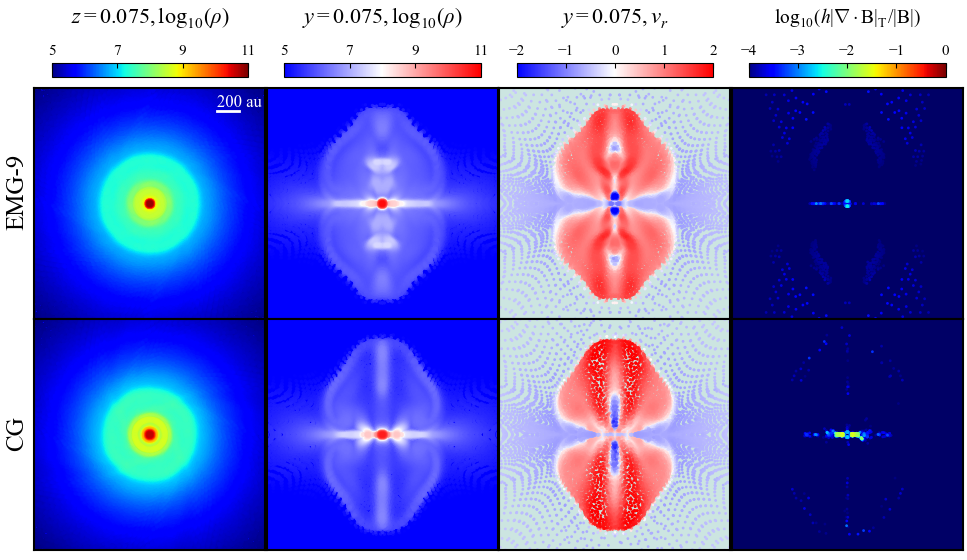}
\caption{{Collapse of a rotating, magnetized core at time $t=0.0366{\rm t}_{\rm pc}$. We compare the EMG-9 and CG schemes, as labelled (top-to-bottom). Each column shows a map of a fluid quantity. Scale bar shows $200$ au. Each panel has a side length of $0.01$ pc. 
Left: density $\log_{10} \left(\rho~({\rm M}_{\bigodot}/{\rm pc}^{3})\right)$ in a slice through the plane $z = 0.075$.
Middle left: density $\log_{10} \left(\rho~({\rm M}_{\bigodot}/{\rm pc}^{3})\right)$ in a slice through the plane $y = 0.075$.
Middle right: radial velocity $v_r$ ($\mathrm{km\,s^{-1}}$) in a slice through the plane $y = 0.075$.
Right: the map of the divergence error $\log_{10}(h_i|\nabla\cdot \mathbf{B}|_{i,{\rm T}}/|\mathbf{B}_i|)$ in a slice through the plane $y = 0.075$.
}}
\label{Fig:num9-1}
\end{figure*}

\begin{figure*}[!tp]
\centering
\includegraphics[width=1.0\linewidth]{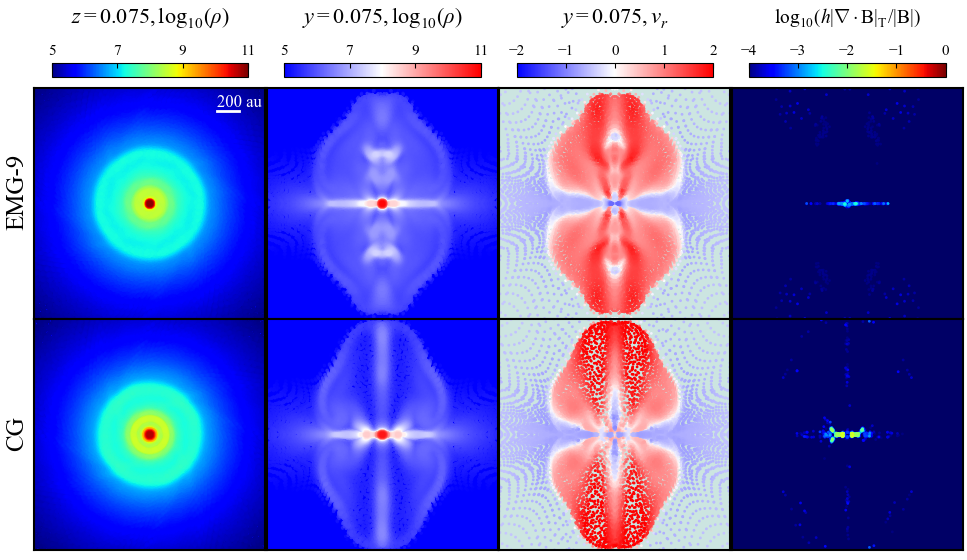}
\caption{{Collapse of a rotating, magnetized core at time $t=0.037{\rm t}_{\rm pc}$. We compare the EMG-9 and CG schemes, as labelled (top-to-bottom). Each column shows a map of a fluid quantity. Scale bar shows $200$ au. Each panel has a side length of $0.01$ pc. 
Left: density $\log_{10} \left(\rho~({\rm M}_{\bigodot}/{\rm pc}^{3})\right)$ in a slice through the plane $z = 0.075$.
Middle left: density $\log_{10} \left(\rho~({\rm M}_{\bigodot}/{\rm pc}^{3})\right)$ in a slice through the plane $y = 0.075$.
Middle right: radial velocity $v_r$ ($\mathrm{km\,s^{-1}}$) in a slice through the plane $y = 0.075$.
Right: the map of the divergence error $\log_{10}(h_i|\nabla\cdot \mathbf{B}|_{i,{\rm T}}/|\mathbf{B}_i|)$ in a slice through the plane $y = 0.075$.
}}
\label{Fig:num9-2}
\end{figure*}

\begin{figure*}[!tp]
\centering
\includegraphics[width=0.9\linewidth]{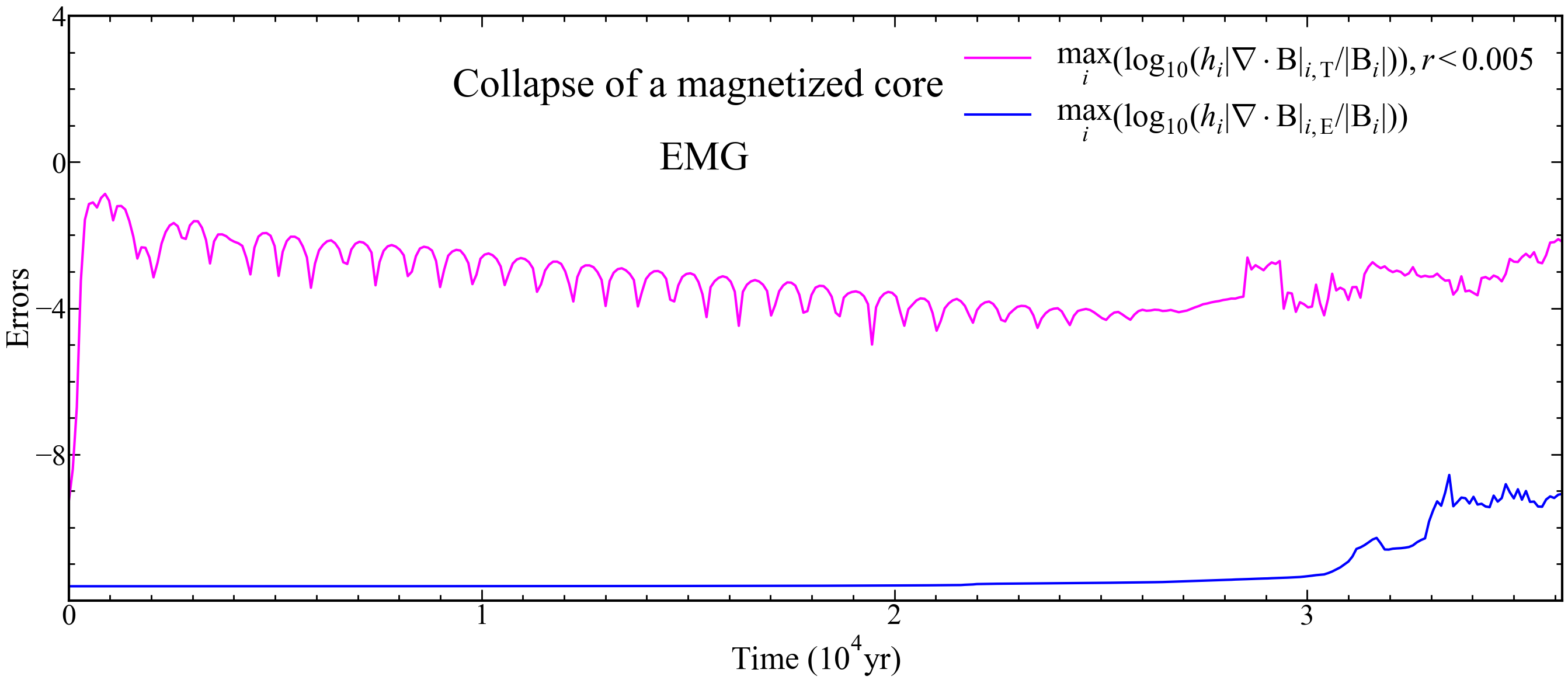}
\caption{{Collapse of a rotating, magnetized core. We present the time evolution of the divergence errors $\max_{i\in \Omega_{0.005\,{\rm pc}}}(\log_{10}(h_i|\nabla\cdot \mathbf{B}|_{i,{\rm T}}/|\mathbf{B}_i|))$ and $\max_{i\in P}(\log_{10}(h_i|\nabla\cdot \mathbf{B}|_{i,{\rm E}}/|\mathbf{B}_i|))$, for the collapse of a magnetized core obtained with the EMG scheme over the interval $[0, 3.618\times 10^4 {\rm yr}]$.}}
\label{Fig:num9-3}
\end{figure*}

Following \citet{Hennebelle2008} and \citet{Hopkins2016a}, we adopt a 3D box with side length $0.15\,{\rm pc}$. Periodic boundary conditions are imposed on the hydrodynamic quantities, while self-gravity is computed without periodic boundary. At the box center, a uniform-density spherical core of mass $1 {\rm M}_{\bigodot}$ and radius $R_0 = 0.015\,{\rm pc}$ is embedded within a cube of edge length $0.03\,{\rm pc}$ and uniformly discretized using $128^3$ particles. Then we select only the particles inside the sphere. The remaining domain is filled with a low-density background medium whose density is roughly $360$ times lower than the core density; in total, approximately $1.8\times 10^6$ particles are distributed across the full $0.15\,{\rm pc}$ box. The spherical core is initialized in rigid-body rotation with a rotation period of $4.7 \times 10^5$ yr. A uniform vertical magnetic field $(0,0,B_0)$ is assigned throughout the domain, where $B_0=61 \mu {G}$, corresponding to a mass-to-flux over critical mass-to-flux ratio of $10$. During the entire evolutionary sequence, the system obeys the barotropic equation of state $P_{\rm gas}=(0.2\text{km~s}^{-1})^2\rho\sqrt{1+(\rho/\rho_c)^{4/3}}$, with $\rho_c=10^{-14}\mathrm{g\,cm^{-3}}$. The value of $N_{\rm NGB}$ is set to $96$. 

We evolve the system over the time interval $[0,0.037\,{\rm t}_{\rm pc}]\approx [0,3.618 \times 10^4 {\rm yr}] ~ (1~{\rm t}_{\rm pc} = 3.085678\times 10^{13} {\rm s})$ and use $\Omega_{0.005\,{\rm pc}}$ to denote the region with a radius of $0.005\,{\rm pc}$ centered at $(0.075,0.075,0.075)$. The iteration stopping criterion for the EMG scheme is set as follows: for $t<0.03\,{\rm t}_{\rm pc}$, a fixed iteration number is set to $N_{\rm max}=10$, i.e., $10$ iterations; for $t\ge 0.03\,{\rm t}_{\rm pc}$, the divergence error $\max_{i}(|V\nabla\cdot \mathbf{B}|_{i,{\rm T}})$ over the region $\Omega_{0.005\,{\rm pc}}$ satisfies $\max_{i\in \Omega_{0.005\,{\rm pc}}}(|V\nabla\cdot \mathbf{B}|_{i,{\rm T}})<10^{-9}$. Driven by self-gravity, the rotating spherical core undergoes gravitational collapse, and outflows and jets emerge after one free-fall time. In Figures~\ref{Fig:num9-1} and~\ref{Fig:num9-2}, we show slices of the density $\log_{10} \left(\rho~({\rm M}_{\bigodot}/{\rm pc}^{3})\right)$ and radial velocity $v_r$ ($\mathrm{km\,s^{-1}}$) at $t = 0.0366{\rm t}_{\rm pc}$ and $0.037{\rm t}_{\rm pc}$. Each panel displays a square domain spanning $[0.07,0.08]\times[0.07,0.08]$. Identical slice thicknesses are adopted for both the EMG and CG schemes. Although the CG scheme suppresses divergence errors, residual divergence errors limit its ability to resolve jet profiles in detail. In contrast, our EMG scheme effectively controls the divergence errors, and clearly resolves the compact dense protostellar core, bipolar outflows, and central jets. Figures~\ref{Fig:num9-1} and~\ref{Fig:num9-2} demonstrate that the EMG scheme produces a denser core and more detailed central jet structures relative to the CG scheme. In Figure~\ref{Fig:num9-3}, we present the time evolution of the divergence errors obtained with the EMG scheme over the interval $[0, 3.618\times 10^4 {\rm yr}]$. For $t<0.029t_{\mathrm{pc}}$, the system is gravity-dominated and exhibits advective features. Similar to the field-loop advection test, the divergence error $\max_{i\in \Omega_{0.005\,{\rm pc}}}(h_i|\nabla\cdot \mathbf{B}|_{i,{\rm T}}/|\mathbf{B}_i|)$ decreases steadily. At approximately $t=0.029t_{\mathrm{pc}}$, the system undergoes nonlinear coupling and adaptive time-step evolution, and the divergence error fluctuates irregularly. Subject to the iteration stopping criterion of the EMG scheme, the divergence error $\max_{i\in \Omega_{0.005\,{\rm pc}}}(h_i|\nabla\cdot \mathbf{B}|_{i,{\rm T}}/|\mathbf{B}_i|)$ is eventually bounded by $10^{-2}$. Our EMG scheme provides an effective constraint on the divergence error $\max_{i\in \Omega_{0.005\,{\rm pc}}}(|V\nabla\cdot \mathbf{B}|_{i,{\rm T}})$ and maintains the divergence-free condition $\nabla \cdot \mathbf{B}_{i,\rm E} = 0$ to machine precision throughout the entire evolutionary sequence. For $t > 0.03t_{\mathrm{pc}}$, the significant increase in the divergence error $\max_{i\in P}(\log_{10}(h_i|\nabla\cdot \mathbf{B}|_{i,{\rm E}}/|\mathbf{B}_i|))$ originates solely from the decrease in particle volume and the variation of the magnetic field. Notably, the favorable numerical performance of the EMG scheme stems from its divergence-preserving capability. Compared with the CG scheme, our EMG scheme achieves better performance in 3D MHD applications involving self-gravity.

\section{Conclusion}
\label{sect:5}
{
In this paper, we study an extended modified-gradient (EMG) scheme for meshless MHD. The EMG scheme can quantitatively control divergence errors in the equations. We compare the performance of the EMG scheme under different iteration stopping criteria and conclude that EMG-9, which satisfies $\max_{i}(|V\nabla\cdot \mathbf{B}|_{i,\mathrm{T}})<10^{-9}$, achieves the best overall performance.

According to the results of numerical experiments, we confirm that our EMG scheme maintains the divergence-free condition $\nabla \cdot \mathbf{B}_{i,\rm E}=0$ to machine precision and quantitatively controls divergence errors $\max_{i}(|V\nabla\cdot \mathbf{B}|_{i,\mathrm{T}})$ below a preset value throughout the entire evolutionary sequence. In the linear wave and CPAW tests, the EMG scheme achieves second-order convergence. In the Brio-Wu shock tube test, the numerical results obtained by the EMG scheme effectively suppress spurious oscillations and are in excellent agreement with those of the MG scheme. In the field loop test, the EMG scheme yields results at the long time $t=20$ that are almost identical to the initial conditions. This demonstrates that the EMG scheme exhibits lower numerical dissipation than the CG and Dedner schemes and possesses advantages in controlling divergence errors. In the 2D Orszag-Tang vortex test, our results match the central vortex pattern of the MG and CT schemes at $t=4.0$. More importantly, the EMG scheme produces highly consistent results across different resolutions and captures the contour and features of the CT results in all cases. In the magnetized blast wave and magnetic rotor test cases, the EMG scheme also performs well. In the magnetorotational instability test, the EMG scheme closely matches the linear growth of the MG scheme and achieves lower dissipation and a higher saturated amplitude under a relaxed yet still very tight divergence bound. In the 3D Orszag-Tang vortex test, the EMG scheme produces highly regular numerical results, whereas the CG scheme fails to maintain well-behaved flow structures. In the self-gravitating magnetized protostellar core collapse test, the EMG scheme captures more detailed outflow and jet phenomena compared with the CG scheme.

In conclusion, the novel EMG scheme is robust and effective at controlling divergence errors in meshless numerical MHD simulations. It provides a promising alternative for astrophysical MHD simulations.
}

\normalem
\begin{acknowledgements}
We acknowledge the support from the National Natural Science Foundation of China (No. 12301504), the National Key Research and Development Program of China (Grant No. 2023YFB3002501), the Natural Science Foundation of Hubei Province (No. 2024AFB722), Hubei Province University's outstanding young and middle-aged scientific and technological innovation team project (No. T2023020), and Talent Introduction Project of Hubei Normal University in 2023 (Grant No. HS2023RC051). We thank the referee for comments that helped improve the paper.
\end{acknowledgements}

\bibliographystyle{raa}
\bibliography{ref-ms2026-0498}

@ARTICLE{Marinacci2018,
       author = {{Marinacci}, Federico and {Vogelsberger}, Mark and {Pakmor}, R{\"u}diger and {Torrey}, Paul and {Springel}, Volker and {Hernquist}, Lars and {Nelson}, Dylan and {Weinberger}, Rainer and {Pillepich}, Annalisa and {Naiman}, Jill and {Genel}, Shy},
        title = "{First results from the IllustrisTNG simulations: radio haloes and magnetic fields}",
      journal = {\mnras},
         year = 2018,
        month = nov,
       volume = {480},
       number = {4},
        pages = {5113-5139},
          doi = {10.1093/mnras/sty2206},
archivePrefix = {arXiv},
       eprint = {1707.03396},
 primaryClass = {astro-ph.CO},
       adsurl = {https://ui.adsabs.harvard.edu/abs/2018MNRAS.480.5113M}
}

@ARTICLE{Stone2020,
       author = {{Stone}, James M. and {Tomida}, Kengo and {White}, Christopher J. and {Felker}, Kyle G.},
        title = "{The Athena++ Adaptive Mesh Refinement Framework: Design and Magnetohydrodynamic Solvers}",
      journal = {\apjs},
         year = 2020,
        month = jul,
       volume = {249},
       number = {1},
          eid = {4},
        pages = {4},
          doi = {10.3847/1538-4365/ab929b},
archivePrefix = {arXiv},
       eprint = {2005.06651},
 primaryClass = {astro-ph.IM},
       adsurl = {https://ui.adsabs.harvard.edu/abs/2020ApJS..249....4S}
}

@ARTICLE{Brio1988,
       author = {{Brio}, M. and {Wu}, C.~C.},
        title = "{An Upwind Differencing Scheme for the Equations of Ideal Magnetohydrodynamics}",
      journal = {Journal of Computational Physics},
         year = 1988,
        month = apr,
       volume = {75},
       number = {2},
        pages = {400-422},
          doi = {10.1016/0021-9991(88)90120-9},
       adsurl = {https://ui.adsabs.harvard.edu/abs/1988JCoPh..75..400B}
}

@ARTICLE{Gaburov2011,
       author = {{Gaburov}, Evghenii and {Nitadori}, Keigo},
        title = "{Astrophysical weighted particle magnetohydrodynamics}",
      journal = {\mnras},
         year = 2011,
        month = jun,
       volume = {414},
       number = {1},
        pages = {129-154},
          doi = {10.1111/j.1365-2966.2011.18313.x},
archivePrefix = {arXiv},
       eprint = {1006.4159},
 primaryClass = {astro-ph.IM},
       adsurl = {https://ui.adsabs.harvard.edu/abs/2011MNRAS.414..129G}
}

@ARTICLE{Helzel2011,
       author = {{Helzel}, Christiane and {Rossmanith}, James A. and {Taetz}, Bertram},
        title = "{An unstaggered constrained transport method for the 3D ideal magnetohydrodynamic equations}",
      journal = {Journal of Computational Physics},
         year = 2011,
        month = may,
       volume = {230},
       number = {10},
        pages = {3803-3829},
          doi = {10.1016/j.jcp.2011.02.009},
archivePrefix = {arXiv},
       eprint = {1007.2606},
 primaryClass = {math.NA},
       adsurl = {https://ui.adsabs.harvard.edu/abs/2011JCoPh.230.3803H}
}

@ARTICLE{Hopkins2015,
       author = {{Hopkins}, Philip F.},
        title = "{A new class of accurate, mesh-free hydrodynamic simulation methods}",
      journal = {\mnras},
         year = 2015,
        month = jun,
       volume = {450},
       number = {1},
        pages = {53-110},
          doi = {10.1093/mnras/stv195},
archivePrefix = {arXiv},
       eprint = {1409.7395},
 primaryClass = {astro-ph.CO},
       adsurl = {https://ui.adsabs.harvard.edu/abs/2015MNRAS.450...53H}
}

@ARTICLE{Hopkins2016a,
       author = {{Hopkins}, Philip F. and {Raives}, Matthias J.},
        title = "{Accurate, meshless methods for magnetohydrodynamics}",
      journal = {\mnras},
         year = 2016,
        month = jan,
       volume = {455},
       number = {1},
        pages = {51-88},
          doi = {10.1093/mnras/stv2180},
archivePrefix = {arXiv},
       eprint = {1505.02783},
 primaryClass = {astro-ph.IM},
       adsurl = {https://ui.adsabs.harvard.edu/abs/2016MNRAS.455...51H}
}

@ARTICLE{Hopkins2016b,
       author = {{Hopkins}, Philip F.},
        title = "{A constrained-gradient method to control divergence errors in numerical MHD}",
      journal = {\mnras},
         year = 2016,
        month = oct,
       volume = {462},
       number = {1},
        pages = {576-587},
          doi = {10.1093/mnras/stw1578},
archivePrefix = {arXiv},
       eprint = {1509.07877},
 primaryClass = {astro-ph.IM},
       adsurl = {https://ui.adsabs.harvard.edu/abs/2016MNRAS.462..576H}
}

@ARTICLE{Gingold1977,
       author = {{Gingold}, R.~A. and {Monaghan}, J.~J.},
        title = "{Smoothed particle hydrodynamics: theory and application to non-spherical stars.}",
      journal = {\mnras},
         year = 1977,
        month = nov,
       volume = {181},
        pages = {375-389},
          doi = {10.1093/mnras/181.3.375},
       adsurl = {https://ui.adsabs.harvard.edu/abs/1977MNRAS.181..375G}
}

@ARTICLE{Lucy1977,
       author = {{Lucy}, L.~B.},
        title = "{A numerical approach to the testing of the fission hypothesis.}",
      journal = {\aj},
         year = 1977,
        month = dec,
       volume = {82},
        pages = {1013-1024},
          doi = {10.1086/112164},
       adsurl = {https://ui.adsabs.harvard.edu/abs/1977AJ.....82.1013L}
}

@article{Lanson2008a,
author = {Lanson, Nathalie and Vila, Jean-Paul},
title = {Renormalized Meshfree Schemes I: Consistency, Stability, and Hybrid Methods for Conservation Laws},
journal = {SIAM Journal on Numerical Analysis},
volume = {46},
number = {4},
pages = {1912-1934},
year = {2008},
doi = {10.1137/S0036142903427718},

eprint = { https://doi.org/10.1137/S0036142903427718}

}

@article{Lanson2008b,
author = {Lanson, Nathalie and Vila, Jean-Paul},
title = {Renormalized Meshfree Schemes II: Convergence for Scalar Conservation Laws},
journal = {SIAM Journal on Numerical Analysis},
volume = {46},
number = {4},
pages = {1935-1964},
year = {2008},
doi = {10.1137/S003614290444739X},

eprint = {https://doi.org/10.1137/S003614290444739X}

}

@ARTICLE{Mocz2014,
       author = {{Mocz}, Philip and {Vogelsberger}, Mark and {Hernquist}, Lars},
        title = "{A constrained transport scheme for MHD on unstructured static and moving meshes}",
      journal = {\mnras},
         year = 2014,
        month = jul,
       volume = {442},
       number = {1},
        pages = {43-55},
          doi = {10.1093/mnras/stu865},
archivePrefix = {arXiv},
       eprint = {1402.5963},
 primaryClass = {astro-ph.IM},
       adsurl = {https://ui.adsabs.harvard.edu/abs/2014MNRAS.442...43M}
}

@ARTICLE{Mocz2016,
       author = {{Mocz}, Philip and {Pakmor}, R{\"u}diger and {Springel}, Volker and {Vogelsberger}, Mark and {Marinacci}, Federico and {Hernquist}, Lars},
        title = "{A moving mesh unstaggered constrained transport scheme for magnetohydrodynamics}",
      journal = {\mnras},
         year = 2016,
        month = nov,
       volume = {463},
       number = {1},
        pages = {477-488},
          doi = {10.1093/mnras/stw2004},
archivePrefix = {arXiv},
       eprint = {1606.02310},
 primaryClass = {astro-ph.IM},
       adsurl = {https://ui.adsabs.harvard.edu/abs/2016MNRAS.463..477M}
}

@ARTICLE{Orszag1979,
       author = {{Orszag}, S.~A. and {Tang}, C. -M.},
        title = "{Small-scale structure of two-dimensional magnetohydrodynamic turbulence}",
      journal = {Journal of Fluid Mechanics},
         year = 1979,
        month = jan,
       volume = {90},
        pages = {129-143},
          doi = {10.1017/S002211207900210X},
       adsurl = {https://ui.adsabs.harvard.edu/abs/1979JFM....90..129O}
}

@ARTICLE{Price2010,
       author = {{Price}, Daniel J.},
        title = "{Smoothed Particle Magnetohydrodynamics - IV. Using the vector potential}",
      journal = {\mnras},
         year = 2010,
        month = jan,
       volume = {401},
       number = {3},
        pages = {1475-1499},
          doi = {10.1111/j.1365-2966.2009.15763.x},
archivePrefix = {arXiv},
       eprint = {0909.2469},
 primaryClass = {astro-ph.IM},
       adsurl = {https://ui.adsabs.harvard.edu/abs/2010MNRAS.401.1475P}
}

@article{Rossmanith2006,
author = { Rossmanith, James A.},
title = {An Unstaggered, High‐Resolution Constrained Transport Method for Magnetohydrodynamic Flows},
journal = {SIAM Journal on Scientific Computing},
volume = {28},
number = {5},
pages = {1766-1797},
year = {2006},
doi = {10.1137/050627022},

eprint = {https://doi.org/10.1137/050627022}

}

@ARTICLE{Xiao2013,
       author = {{Xiao}, Jianyuan and {Liu}, Jian and {Qin}, Hong and {Yu}, Zhi},
        title = "{A variational multi-symplectic particle-in-cell algorithm with smoothing functions for the Vlasov-Maxwell system}",
      journal = {Physics of Plasmas},
         year = 2013,
        month = oct,
       volume = {20},
       number = {10},
          eid = {102517},
        pages = {102517},
          doi = {10.1063/1.4826218},
       adsurl = {https://ui.adsabs.harvard.edu/abs/2013PhPl...20j2517X}
}

@ARTICLE{Qin2016,
       author = {{Qin}, Hong and {Liu}, Jian and {Xiao}, Jianyuan and {Zhang}, Ruili and {He}, Yang and {Wang}, Yulei and {Sun}, Yajuan and {Burby}, Joshua W. and {Ellison}, Leland and {Zhou}, Yao},
        title = "{Canonical symplectic particle-in-cell method for long-term large-scale simulations of the Vlasov-Maxwell equations}",
      journal = {Nuclear Fusion},
         year = 2016,
        month = jan,
       volume = {56},
       number = {1},
          eid = {014001},
        pages = {014001},
          doi = {10.1088/0029-5515/56/1/014001},
archivePrefix = {arXiv},
       eprint = {1503.08334},
 primaryClass = {physics.plasm-ph},
       adsurl = {https://ui.adsabs.harvard.edu/abs/2016NucFu..56a4001Q}
}

@article{DEDNER2002,
title = {Hyperbolic Divergence Cleaning for the MHD Equations},
journal = {Journal of Computational Physics},
volume = {175},
number = {2},
pages = {645-673},
year = {2002},
issn = {0021-9991},
doi = {https://doi.org/10.1006/jcph.2001.6961},
author = {A. Dedner and F. Kemm and D. Kr\"oner and C.-D. Munz and T. Schnitzer and M. Wesenberg}
}

@ARTICLE{Hennebelle2008,
author = {{Hennebelle}, P. and {Fromang}, S.},
title = "{Magnetic processes in a collapsing dense core. I. Accretion and ejection}",
journal = {\aap},
year = {2008},
month = {jan},
volume = {477},
number = {1},
pages = {9-24},
doi = {10.1051/0004-6361:20078309},
archivePrefix = {arXiv},
eprint = {0709.2886},
primaryClass = {astro-ph}
}

@ARTICLE{Powell1999,
       author = {{Powell}, Kenneth G. and {Roe}, Philip L. and {Linde}, Timur J. and {Gombosi}, Tamas I. and {De Zeeuw}, Darren L.},
        title = "{A Solution-Adaptive Upwind Scheme for Ideal Magnetohydrodynamics}",
      journal = {Journal of Computational Physics},
         year = 1999,
        month = sep,
       volume = {154},
       number = {2},
        pages = {284-309},
          doi = {10.1006/jcph.1999.6299},
       adsurl = {https://ui.adsabs.harvard.edu/abs/1999JCoPh.154..284P}
}

@ARTICLE{Pakmor2011,
       author = {{Pakmor}, Ruediger and {Bauer}, Andreas and {Springel}, Volker},
        title = "{Magnetohydrodynamics on an unstructured moving grid}",
      journal = {\mnras},
         year = 2011,
        month = dec,
       volume = {418},
       number = {2},
        pages = {1392-1401},
          doi = {10.1111/j.1365-2966.2011.19591.x},
archivePrefix = {arXiv},
       eprint = {1108.1792},
 primaryClass = {astro-ph.IM},
       adsurl = {https://ui.adsabs.harvard.edu/abs/2011MNRAS.418.1392P}
}

@ARTICLE{Brandenburg2010,
       author = {{Brandenburg}, Axel},
        title = "{Magnetic field evolution in simulations with Euler potentials}",
      journal = {\mnras},
         year = 2010,
        month = jan,
       volume = {401},
       number = {1},
        pages = {347-354},
          doi = {10.1111/j.1365-2966.2009.15640.x},
archivePrefix = {arXiv},
       eprint = {0907.1906},
 primaryClass = {astro-ph.CO},
       adsurl = {https://ui.adsabs.harvard.edu/abs/2010MNRAS.401..347B}
}

@ARTICLE{Springel2010,
       author = {{Springel}, Volker},
        title = "{E pur si muove: Galilean-invariant cosmological hydrodynamical simulations on a moving mesh}",
      journal = {\mnras},
         year = 2010,
        month = jan,
       volume = {401},
       number = {2},
        pages = {791-851},
          doi = {10.1111/j.1365-2966.2009.15715.x},
archivePrefix = {arXiv},
       eprint = {0901.4107},
 primaryClass = {astro-ph.CO},
       adsurl = {https://ui.adsabs.harvard.edu/abs/2010MNRAS.401..791S}
}

@ARTICLE{Springel2005,
       author = {{Springel}, Volker},
        title = "{The cosmological simulation code GADGET-2}",
      journal = {\mnras},
         year = 2005,
        month = dec,
       volume = {364},
       number = {4},
        pages = {1105-1134},
          doi = {10.1111/j.1365-2966.2005.09655.x},
archivePrefix = {arXiv},
       eprint = {astro-ph/0505010},
 primaryClass = {astro-ph},
       adsurl = {https://ui.adsabs.harvard.edu/abs/2005MNRAS.364.1105S}
}

@ARTICLE{Borve2001,
       author = {{B{\o}rve}, S. and {Omang}, M. and {Trulsen}, J.},
        title = "{Regularized Smoothed Particle Hydrodynamics: A New Approach to Simulating Magnetohydrodynamic Shocks}",
      journal = {\apj},
         year = 2001,
        month = nov,
       volume = {561},
       number = {1},
        pages = {82-93},
          doi = {10.1086/323228},
       adsurl = {https://ui.adsabs.harvard.edu/abs/2001ApJ...561...82B}
}

@ARTICLE{Hawley1995,
       author = {{Hawley}, John F. and {Stone}, James M.},
        title = "{MOCCT: A numerical technique for astrophysical MHD}",
      journal = {Computer Physics Communications},
         year = 1995,
        month = aug,
       volume = {89},
       number = {1-3},
        pages = {127-148},
          doi = {10.1016/0010-4655(95)00190-Q},
       adsurl = {https://ui.adsabs.harvard.edu/abs/1995CoPhC..89..127H}
}

@ARTICLE{Kawai2013,
       author = {{Kawai}, Soshi},
        title = "{Divergence-free-preserving high-order schemes for magnetohydrodynamics: An artificial magnetic resistivity method}",
      journal = {Journal of Computational Physics},
         year = 2013,
        month = oct,
       volume = {251},
        pages = {292-318},
          doi = {10.1016/j.jcp.2013.05.033},
       adsurl = {https://ui.adsabs.harvard.edu/abs/2013JCoPh.251..292K}
}

@ARTICLE{Li2021,
       author = {{Li}, Lingxiao and {Zhang}, Donghang and {Zheng}, Weiying},
        title = "{A constrained transport divergence-free finite element method for incompressible MHD equations}",
      journal = {Journal of Computational Physics},
         year = 2021,
        month = mar,
       volume = {428},
          eid = {109980},
        pages = {109980},
          doi = {10.1016/j.jcp.2020.109980},
archivePrefix = {arXiv},
       eprint = {2008.09244},
 primaryClass = {math.NA},
       adsurl = {https://ui.adsabs.harvard.edu/abs/2021JCoPh.42809980L}
}

@ARTICLE{Stasyszyn2013,
       author = {{Stasyszyn}, F.~A. and {Dolag}, K. and {Beck}, A.~M.},
        title = "{A divergence-cleaning scheme for cosmological SPMHD simulations}",
      journal = {\mnras},
         year = 2013,
        month = jan,
       volume = {428},
       number = {1},
        pages = {13-27},
          doi = {10.1093/mnras/sts018},
archivePrefix = {arXiv},
       eprint = {1205.4169},
 primaryClass = {astro-ph.IM},
       adsurl = {https://ui.adsabs.harvard.edu/abs/2013MNRAS.428...13S}
}

@ARTICLE{Stasyszyn2015,
       author = {{Stasyszyn}, Federico A. and {Elstner}, Detlef},
        title = "{A vector potential implementation for smoothed particle magnetohydrodynamics}",
      journal = {Journal of Computational Physics},
         year = 2015,
        month = feb,
       volume = {282},
        pages = {148-156},
          doi = {10.1016/j.jcp.2014.11.011},
archivePrefix = {arXiv},
       eprint = {1411.3290},
 primaryClass = {astro-ph.IM},
       adsurl = {https://ui.adsabs.harvard.edu/abs/2015JCoPh.282..148S}
}

@ARTICLE{Stone2008,
       author = {{Stone}, James M. and {Gardiner}, Thomas A. and {Teuben}, Peter and {Hawley}, John F. and {Simon}, Jacob B.},
        title = "{Athena: A New Code for Astrophysical MHD}",
      journal = {\apjs},
         year = 2008,
        month = sep,
       volume = {178},
       number = {1},
        pages = {137-177},
          doi = {10.1086/588755},
archivePrefix = {arXiv},
       eprint = {0804.0402},
 primaryClass = {astro-ph},
       adsurl = {https://ui.adsabs.harvard.edu/abs/2008ApJS..178..137S}
}

@ARTICLE{Tricco2012,
       author = {{Tricco}, Terrence S. and {Price}, Daniel J.},
        title = "{Constrained hyperbolic divergence cleaning for smoothed particle magnetohydrodynamics}",
      journal = {Journal of Computational Physics},
         year = 2012,
        month = aug,
       volume = {231},
       number = {21},
        pages = {7214-7236},
          doi = {10.1016/j.jcp.2012.06.039},
archivePrefix = {arXiv},
       eprint = {1206.6159},
 primaryClass = {astro-ph.IM},
       adsurl = {https://ui.adsabs.harvard.edu/abs/2012JCoPh.231.7214T}
}

@ARTICLE{Toth2000,
       author = {{T{\'o}th}, G{\'a}bor},
        title = "{The {\ensuremath{\nabla}}{\textperiodcentered} B=0 Constraint in Shock-Capturing Magnetohydrodynamics Codes}",
      journal = {Journal of Computational Physics},
         year = 2000,
        month = jul,
       volume = {161},
       number = {2},
        pages = {605-652},
          doi = {10.1006/jcph.2000.6519},
       adsurl = {https://ui.adsabs.harvard.edu/abs/2000JCoPh.161..605T}
}

@article{LOPES2018,
       author = {{Lopes}, Muller Moreira and {Deiterding}, Ralf and {Gomes}, Anna Karina Fontes and {Mendes}, Odim and {Domingues}, Margarete O. },
        title = {An ideal compressible magnetohydrodynamic solver with parallel block-structured adaptive mesh refinement},
      journal = {Computers \& Fluids},
       volume = {173},
        pages = {293-298},
         year = {2018},
         issn = {0045-7930},
          doi = {https://doi.org/10.1016/j.compfluid.2018.01.032},
          url = {https://www.sciencedirect.com/science/article/pii/S0045793018300410}
}

@ARTICLE{Balbus1991,
       author = {{Balbus}, Steven A. and {Hawley}, John F.},
        title = "{A Powerful Local Shear Instability in Weakly Magnetized Disks. I. Linear Analysis}",
      journal = {\apj},
         year = 1991,
        month = jul,
       volume = {376},
        pages = {214},
          doi = {10.1086/170270},
       adsurl = {https://ui.adsabs.harvard.edu/abs/1991ApJ...376..214B}
}

@ARTICLE{Balbus1998,
       author = {{Balbus}, Steven A. and {Hawley}, John F.},
        title = "{Instability, turbulence, and enhanced transport in accretion disks}",
      journal = {Reviews of Modern Physics},
         year = 1998,
        month = jan,
       volume = {70},
       number = {1},
        pages = {1-53},
          doi = {10.1103/RevModPhys.70.1},
       adsurl = {https://ui.adsabs.harvard.edu/abs/1998RvMP...70....1B}
}

@ARTICLE{Guan2008,
       author = {{Guan}, Xiaoyue and {Gammie}, Charles F.},
        title = "{Axisymmetric Shearing Box Models of Magnetized Disks}",
      journal = {\apjs},
         year = 2008,
        month = jan,
       volume = {174},
       number = {1},
        pages = {145-157},
          doi = {10.1086/521147},
       adsurl = {https://ui.adsabs.harvard.edu/abs/2008ApJS..174..145G}
}

@ARTICLE{Tu2026,
       author = {{Tu}, Xiongbiao and {Wang}, Qiao and {Gao}, Liang and {Tang}, Yifa},
        title = "{Modified-gradient methods for exact divergence-free in meshless magnetohydrodynamics}",
      journal = {Journal of Computational Physics},
         year = 2026,
        month = jul,
       volume = {557},
          eid = {114823},
        pages = {114823},
          doi = {10.1016/j.jcp.2026.114823},
archivePrefix = {arXiv},
       eprint = {2603.04077},
 primaryClass = {astro-ph.IM},
       adsurl = {https://ui.adsabs.harvard.edu/abs/2026JCoPh.55714823T}
}

@ARTICLE{Mao2025,
       author = {{Mao}, Shipeng and {Xi}, Ruijie},
        title = "{An incompressibility, div $B = 0$ preserving, current density, helicity, energy-conserving finite element method for incompressible MHD systems}",
      journal = {Journal of Computational Physics},
         year = 2025,
        month = oct,
       volume = {538},
          eid = {114130},
        pages = {114130},
          doi = {10.1016/j.jcp.2025.114130},
       adsurl = {https://ui.adsabs.harvard.edu/abs/2025JCoPh.53814130M}
}

@ARTICLE{Tricco2013,
       author = {{Tricco}, Terrence S. and {Price}, Daniel J.},
        title = "{A switch to reduce resistivity in smoothed particle magnetohydrodynamics}",
      journal = {\mnras},
         year = 2013,
        month = dec,
       volume = {436},
       number = {3},
        pages = {2810-2817},
          doi = {10.1093/mnras/stt1776},
archivePrefix = {arXiv},
       eprint = {1309.5437},
 primaryClass = {astro-ph.IM},
       adsurl = {https://ui.adsabs.harvard.edu/abs/2013MNRAS.436.2810T}
}

@ARTICLE{Duffell2011,
       author = {{Duffell}, Paul C. and {MacFadyen}, Andrew I.},
        title = "{TESS: A Relativistic Hydrodynamics Code on a Moving Voronoi Mesh}",
      journal = {\apjs},
         year = 2011,
        month = dec,
       volume = {197},
       number = {2},
          eid = {15},
        pages = {15},
          doi = {10.1088/0067-0049/197/2/15},
archivePrefix = {arXiv},
       eprint = {1104.3562},
 primaryClass = {astro-ph.HE},
       adsurl = {https://ui.adsabs.harvard.edu/abs/2011ApJS..197...15D}
}

@ARTICLE{Gaburov2012,
       author = {{Gaburov}, Evghenii and {Johansen}, Anders and {Levin}, Yuri},
        title = "{Magnetically Levitating Accretion Disks around Supermassive Black Holes}",
      journal = {\apj},
         year = 2012,
        month = oct,
       volume = {758},
       number = {2},
          eid = {103},
        pages = {103},
          doi = {10.1088/0004-637X/758/2/103},
archivePrefix = {arXiv},
       eprint = {1201.4873},
 primaryClass = {astro-ph.GA},
       adsurl = {https://ui.adsabs.harvard.edu/abs/2012ApJ...758..103G}
}

@ARTICLE{Pakmor2013,
       author = {{Pakmor}, R{\"u}diger and {Springel}, Volker},
        title = "{Simulations of magnetic fields in isolated disc galaxies}",
      journal = {\mnras},
         year = 2013,
        month = jun,
       volume = {432},
       number = {1},
        pages = {176-193},
          doi = {10.1093/mnras/stt428},
archivePrefix = {arXiv},
       eprint = {1212.1452},
 primaryClass = {astro-ph.CO},
       adsurl = {https://ui.adsabs.harvard.edu/abs/2013MNRAS.432..176P}
}

@ARTICLE{Brackbill1980,
       author = {{Brackbill}, J.~U. and {Barnes}, D.~C.},
        title = "{The Effect of Nonzero {\ensuremath{\nabla}} {\textperiodcentered} B on the numerical solution of the magnetohydrodynamic equations}",
      journal = {Journal of Computational Physics},
         year = 1980,
        month = may,
       volume = {35},
       number = {3},
        pages = {426-430},
          doi = {10.1016/0021-9991(80)90079-0},
       adsurl = {https://ui.adsabs.harvard.edu/abs/1980JCoPh..35..426B}
}

@ARTICLE{Tu2022,
       author = {{Tu}, Xiongbiao and {Wang}, Qiao and {Zheng}, Haonan and {Gao}, Liang},
        title = "{Meshless methods for magnetohydrodynamics with vector potential}",
      journal = {Journal of Computational Physics},
         year = 2022,
        month = dec,
       volume = {470},
          eid = {111596},
        pages = {111596},
          doi = {10.1016/j.jcp.2022.111596},
archivePrefix = {arXiv},
       eprint = {2202.03761},
 primaryClass = {astro-ph.IM},
       adsurl = {https://ui.adsabs.harvard.edu/abs/2022JCoPh.47011596T}
}

@ARTICLE{Onate1996,
       author = {{O{\~n}ate}, E. and {Idelsohn}, S. and {Zienkiewicz}, O.~C. and {Taylor}, R.~L.},
        title = "{a Finite Point Method in Computational Mechanics. Applications to Convective Transport and Fluid Flow}",
      journal = {International Journal for Numerical Methods in Engineering},
         year = 1996,
        month = nov,
       volume = {39},
       number = {22},
        pages = {3839-3866},
          doi = {10.1002/(SICI)1097-0207(19961130)39:22<3839::AID-NME27>3.0.CO;2-R},
       adsurl = {https://ui.adsabs.harvard.edu/abs/1996IJNME..39.3839O}
}

@ARTICLE{Luo2008,
       author = {{Luo}, Hong and {Baum}, Joseph D. and {L{\"o}hner}, Rainald},
        title = "{A discontinuous Galerkin method based on a Taylor basis for the compressible flows on arbitrary grids}",
      journal = {Journal of Computational Physics},
         year = 2008,
        month = oct,
       volume = {227},
       number = {20},
        pages = {8875-8893},
          doi = {10.1016/j.jcp.2008.06.035},
       adsurl = {https://ui.adsabs.harvard.edu/abs/2008JCoPh.227.8875L}
}

@ARTICLE{Balsara1999,
       author = {{Balsara}, Dinshaw S. and {Spicer}, Daniel S.},
        title = "{A Staggered Mesh Algorithm Using High Order Godunov Fluxes to Ensure Solenoidal Magnetic Fields in Magnetohydrodynamic Simulations}",
      journal = {Journal of Computational Physics},
         year = 1999,
        month = mar,
       volume = {149},
       number = {2},
        pages = {270-292},
          doi = {10.1006/jcph.1998.6153},
       adsurl = {https://ui.adsabs.harvard.edu/abs/1999JCoPh.149..270B}
}

@ARTICLE{Ding2024,
       author = {{Ding}, Qianqian and {Long}, Xiaonian and {Mao}, Shipeng and {Xi}, Ruijie},
        title = "{Second Order Unconditionally Convergent Fully Discrete Scheme for Incompressible Vector Potential MHD System}",
      journal = {Journal of Scientific Computing},
         year = 2024,
        month = May,
       volume = {100},
       number = {},
        pages = {1},
          doi = {10.1007/s10915-024-02553-x},
       adsurl = {}
}

@ARTICLE{Godunov1972,
       author = {{Godunov}, S. K.},
        title = "{Symmetric form of the magnetohydrodynamic equation}",
      journal = {Numerical Methods for Mechanics of Continuum Medium},
         year = 1972,
       volume = {3},
       number = {1},
        pages = {26-34},
          doi = {},
       adsurl = {}
}

@ARTICLE{Chaudhuri2026,
       author = {{Chaudhuri}, Arghya and {Ghosh}, Apurba and {Garain}, Sudip K.},
        title = "{Outflow from Unmagnetized Shocked Radiative Transonic Accretion Disk Around a Black Hole}",
      journal = {RAA},
         year = 2026,
        month = jul,
       volume = {26},
       number = {7},
          eid = {075009},
        pages = {075009},
          doi = {10.1088/1674-4527/ae577a},
       adsurl = {https://ui.adsabs.harvard.edu/abs/2026RAA....26g5009C}
}

@ARTICLE{Gardiner2005,
       author = {{Gardiner}, Thomas A. and {Stone}, James M.},
        title = "{An unsplit Godunov method for ideal MHD via constrained transport}",
      journal = {Journal of Computational Physics},
         year = 2005,
        month = may,
       volume = {205},
       number = {2},
        pages = {509-539},
          doi = {10.1016/j.jcp.2004.11.016},
archivePrefix = {arXiv},
       eprint = {astro-ph/0501557},
 primaryClass = {astro-ph},
       adsurl = {https://ui.adsabs.harvard.edu/abs/2005JCoPh.205..509G}
}

@ARTICLE{Gardiner2008,
       author = {{Gardiner}, Thomas A. and {Stone}, James M.},
        title = "{An unsplit Godunov method for ideal MHD via constrained transport in three dimensions}",
      journal = {Journal of Computational Physics},
         year = 2008,
        month = apr,
       volume = {227},
       number = {8},
        pages = {4123-4141},
          doi = {10.1016/j.jcp.2007.12.017},
archivePrefix = {arXiv},
       eprint = {0712.2634},
 primaryClass = {astro-ph},
       adsurl = {https://ui.adsabs.harvard.edu/abs/2008JCoPh.227.4123G}
}

\end{document}